\documentclass[aps,prb,preprint,amsmath,amssymb,superscriptaddress,longbibliography]{revtex4-2}

\usepackage{graphicx}
\usepackage{bm}
\usepackage{xcolor}
\usepackage[version=4]{mhchem}

\newcommand{\wienk}{WIEN2k}
\newcommand{\wtw}{W\textsc{ien2wannier}}
\newcommand{\wninety}{W\textsc{annier90}}

\begin{document}

\title{Spin splitting in altermagnets has no new origin}

\author{Joo Yull Rhee}
\email{rheejy@skku.edu}
\affiliation{Department of Physics, Sungkyunkwan University, Suwon 16419, Republic of Korea}

\begin{abstract}
Altermagnets are widely described as a new kind of magnet whose bands are spin split without spin--orbit coupling, so that magnetism and symmetry alone lift the Kramers spin degeneracy. We argue that this description hides what sets the size of the splitting. The exchange splitting of a ferromagnet is also nonrelativistic, and a magnet has no Kramers degeneracy to lift. Spin splitting has one origin in all collinear magnets: each magnetic site splits its states by exchange. In an altermagnet each sublattice is split in this way, exactly as a ferromagnet is. What is called the altermagnetic splitting is the energy difference between the spin-up band of one sublattice and the spin-down band of the other. Its size is therefore set mainly by how the ligands surround the two sublattices, not by the exchange. First-principles calculations and Wannier Hamiltonians for \ce{KRu4O8}, \ce{RuO2}, \ce{MnF2}, \ce{MnTe}, and \ce{CrSb}, in which the exchange and the ligand geometry are varied separately, confirm this. In \ce{KRu4O8} the splitting stays near 0.20~eV while the exchange splitting grows from 0.7 to 1.3~eV. In \ce{RuO2} a nonmagnetic calculation predicts the splitting within about 12\%, and the apical Ru--O bonds carry it. The nonmagnetic separation ceases to set the size only where the sublattices mix, as for the Sb $p$ bands of \ce{CrSb} near the Fermi level; there the splitting grows with the exchange. Large splittings should be sought by engineering the ligands.
\end{abstract}


\maketitle

\section{Introduction}
\label{sec:intro}

Altermagnets are collinear magnets with zero net moment whose bands are nonetheless spin split without spin--orbit coupling~\cite{Smejkal2020,Hayami2019,Yuan2021,Mazin2021,Smejkal2022a,Smejkal2022b}. The splitting depends on the direction of $\bm{k}$ and changes sign under the rotation that relates the two magnetic sublattices. Spin-group symmetry classifies the magnetic structures that allow it~\cite{Smejkal2022a,Smejkal2022b}, and altermagnetism has been presented as a third magnetic phase, distinct from ferromagnetism and antiferromagnetism~\cite{Smejkal2022a}. Many candidate materials have been proposed since~\cite{Smejkal2022a,Wei2024}. Direct evidence is much scarcer. The predicted bands have been seen by photoemission in \ce{MnTe}~\cite{Krempasky2023,Lee2024,Osumi2024} and \ce{CrSb}~\cite{Ding2024,Yang2025}. In \ce{RuO2}, one of the first and most studied candidates, the splitting was inferred from a large anomalous Hall effect~\cite{Feng2022}, but whether \ce{RuO2} orders magnetically at all is now in doubt~\cite{Hiraishi2024,Kessler2024,Smolyanyuk2024}. Attempts to enlarge and control the splitting in known altermagnets, by strain, pressure, or ferroelastic switching, are only beginning~\cite{Zhang2026,Xiong2026}. We argue that part of the reason for this slow progress is conceptual. The way the splitting is usually described does not tell what sets its size, and so it does not tell where to look for a large one.

The splitting is usually described as a spin splitting that needs no spin--orbit coupling, or as the lifting of the Kramers spin degeneracy by magnetic order~\cite{Krempasky2023,Lee2024,Yuan2023}. Both statements are correct, but neither is specific to altermagnets. The exchange splitting of a ferromagnet is also nonrelativistic. It has been the standard example of a spin splitting without spin--orbit coupling since the band theory of ferromagnetism was formulated. A magnet breaks time reversal, so it has no Kramers degeneracy to lift. The twofold degeneracy of a conventional antiferromagnet is protected instead by time reversal combined with inversion or with a translation. In an altermagnet these combinations are absent, and the degeneracy is lost. Described this way, the splitting looks like a new effect of magnetism and symmetry acting together. Symmetry is then used to find where it is allowed, and a large exchange is expected to make it large. Minimal models make the same assumption: they attribute the splitting to the exchange and the anisotropic hopping acting together~\cite{Roig2024,Leeb2024,Lee2025}. What sets the size, and which part of it comes from magnetism, has not been separated quantitatively.

We propose a different view. Spin splitting has one origin in all collinear magnets. Each magnetic site splits its own states by exchange into a spin-up and a spin-down set, and this splitting is nonrelativistic. To see what this implies for altermagnets, note that the term ``spin splitting'' is used in two senses. In the first, one level or one band becomes two. The two partners have the same origin: at a given $\bm{k}$ they sit on the same atom and have the same orbital character. The exchange splitting of a ferromagnet is of this kind. In the second sense, the term denotes the energy difference between a spin-up band and a spin-down band at the same $\bm{k}$, whatever their origin. In a ferromagnet the two senses coincide, so the distinction is rarely needed. In an altermagnet they need not. Each sublattice is spin split in the first sense, exactly as a ferromagnet is, with opposite signs on the two sublattices. Where the nonmagnetic (NM) bands are sublattice polarized, the spin-up band at $\bm{k}$ comes mainly from one sublattice and the spin-down band from the other. The altermagnetic (AM) splitting is then the energy difference between bands of two different sublattices. Its size is set by how far apart these two sublattice bands already lie in the NM phase, and that separation is set by how the ligands surround the two sites. The same overlay of sublattice bands is present in a conventional antiferromagnet, where a symmetry maps the two sublattice bands onto each other at every $\bm{k}$ and hides it. Symmetry decides whether the two sublattice bands are mapped onto each other. The crystal decides how far apart they are. This view makes predictions that the usual one does not: a larger exchange should not give a larger AM splitting, and the ligand geometry should be the control parameter. Parts of this picture have been noted before. \v{S}mejkal \emph{et al.} observed for \ce{KRu4O8} that the AM splitting near the Fermi level copies the crystal-field splitting of the NM bands, each of which is dominated by one sublattice, and attributed the splitting of a higher band to an internal magnetic interaction~\cite{Smejkal2022b}. The minimal model of Roig \emph{et al.} contains the two sublattices explicitly~\cite{Roig2024}. These works did not follow the eigenvectors as the exchange and the geometry were varied separately, and did not establish when the NM separation sets the magnetic splitting and when it does not.

Here we test this view quantitatively. We introduce a sublattice polarization that tells the two senses apart and apply it to \ce{KRu4O8}, \ce{RuO2}, \ce{MnF2}, \ce{MnTe}, and \ce{CrSb}. For bands that are sublattice polarized in the NM phase, the spin-up and spin-down states at a given $\bm{k}$ come from different sublattices, and the AM splitting is the separation of two sublattice bands that already exists in the NM band structure. Where the two sublattices are mixed, as for band 64 of \ce{KRu4O8} and for \ce{CrSb} near the Fermi level, the splitting instead follows the exchange times the difference in sublattice composition. In the two-sublattice model the boundary between the two regimes lies at $|J| = |t_z|$, where the sublattice character of the two spin states changes. Two controlled calculations make the main claim quantitative. In \ce{KRu4O8}, where the moment can be tuned with $U$, the exchange splitting grows linearly with the local moment while the AM splitting saturates at a value set by the sublattice anisotropy. In \ce{RuO2}, deforming the \ce{RuO6} octahedra at fixed lattice changes the AM splitting linearly with the octahedral shape, while the exchange splitting peaks at the real structure and then collapses. A 6\% change of the octahedral shape changes the NM separation by about 25\%, whereas a 43\% drop of the exchange changes the splitting by at most 0.07~eV, about 6\%. A Wannier Hamiltonian identifies the apical Ru--O bonds as the path that carries this dependence. In \ce{CrSb} the Sb $p$ bands near the Fermi level, shared by the two sublattices, mark the limit of the picture: there the splitting still grows with the exchange. A comparison with antiferromagnetic Cr shows the hidden overlay of sublattice bands directly.

This view does not deny the momentum-dependent spin polarization of AM bands, nor the properties that follow from it. Spin-polarized currents, spin-splitter torques, tunneling magnetoresistance, and an anomalous Hall effect without net magnetization all remain, and so does the advantage of altermagnets over conventional antiferromagnets. What changes is the interpretation of where the splitting comes from, and with it the strategy for making it larger. Our results show that the AM splitting is not a new kind of spin splitting created by magnetism and symmetry together. It is the familiar exchange splitting of each sublattice, measured between two sublattices whose bands the ligands have already separated. Symmetry decides whether this separation can appear between spin-up and spin-down bands. Magnetism attaches the spin labels. For sublattice-polarized bands, the ligands set the size. Where the sublattices mix, the exchange also enters, but only through a difference in composition that exists because the two environments differ. The search for large splittings should therefore turn from symmetry screening and stronger exchange to the design of ligand environments.

\section{Computational methods}
\label{sec:methods}

\subsection{Electronic-structure calculations}

All calculations used the full-potential linearized augmented plane wave method with local orbitals as implemented in \wienk{}~\cite{Blaha2019}, in the scalar-relativistic approximation without spin--orbit coupling, and the generalized gradient approximation of Perdew, Burke, and Ernzerhof~\cite{Perdew1996}. Brillouin-zone integrations used the tetrahedron method with 5000 $\bm{k}$ points in the full zone, and self-consistency was reached when the total energy changed by less than 0.1~$\mu$Ry between iterations. Correlation on the $d$ shells of the magnetic atoms was treated within GGA$+U$~\cite{Anisimov1993} in the fully localized-limit form, with an effective $U$ and $J = 0$. We used $U = 0.125$~Ry (1.70~eV) on Ru $4d$ for \ce{RuO2} and $U = 0.331$~Ry (4.50~eV) on Mn $3d$ for \ce{MnF2} and \ce{MnTe} in Fig.~\ref{figgen}. For \ce{KRu4O8}, $U$ on Ru $4d$ was varied from 0.070 to 0.100~Ry, and for \ce{MnTe} from 0.00 to 0.32~Ry. The quantitative \ce{MnTe} results of Sec.~\ref{sec:results} and the \ce{MnTe} Wannier Hamiltonian use $U = 0.32$~Ry from this scan; the slightly different value 0.331~Ry was used only for Fig.~\ref{figgen}. For \ce{CrSb} we used $U = 0.148$~Ry (2.01~eV) on Cr $3d$. The antiferromagnetic Cr metal used for comparison in Sec.~\ref{sec:results} was treated without $U$. The AM and antiferromagnetic states have antiparallel moments on the two magnetic sublattices. For Cr the bcc cell is used as a two-site simple cubic cell, and the fixed-spin-moment calculation constrains the net moment of this cell to 0.1~$\mu_B$. Structures, basis parameters, and $\bm{k}$ paths are given in Supplemental Note~1. Further computational details are given in the Supplemental Material~\cite{SM}.

\subsection{Sublattice polarization and band tracking}

Orbital characters are the partial charges inside the muffin-tin spheres, and $P$ is defined by Eq.~(\ref{eq:P}) with the $d$ weights of the two magnetic sites. In all compounds the two sublattices are related by a spin-group operation $[C_2\|R]$, where $C_2$ reverses the spin and $R$ is a crystal rotation, possibly combined with a translation. It gives $E_{n\downarrow}(\bm{k}) = E_{n\uparrow}(R\bm{k})$, which we checked on all paths to within 3~meV, and it maps the orbital weights of site 1 onto those of site 2. The paths are chosen so that their two halves are related by $R$. The AM energy difference is then obtained from one spin channel as $E_{n\uparrow}(\bm{k}) - E_{n\uparrow}(R\bm{k})$, which avoids any ambiguity in pairing band indices between the two spin channels. Where two bands cross, each band is followed by its orbital character, not by the energy order of the band indices (Supplemental Note~2).

\subsection{Definitions of the exchange splitting}

The same-site exchange splitting $\Delta\varepsilon_{\rm exch}$ separates the spin-up and spin-down states of the same orbital on the same site. In \ce{KRu4O8} it is the gap between bands 62 and 63 at $\Gamma$, where $R\Gamma = \Gamma$. In \ce{RuO2} it is the energy difference at M between the spin-up and spin-down states of the same band, identified by the band shape and the Ru1/Ru2 weights; the same value is found at $\Gamma$ and M$'$. In \ce{MnTe} it is the difference of the $d$-weighted mean energies of the empty Mn1 spin-down states and the occupied Mn1 spin-up states at the same $\bm{k}$, averaged over the path. The separation of the Mn $d$ peaks in the spin-resolved density of states is 6--9\% larger, because the two peaks need not come from the same orbitals (Supplemental Table~5).

\subsection{Two-sublattice model}

At a given $\bm{k}$ we take one orbital on each sublattice, with energies $\varepsilon_0 \pm t_z(\bm{k})$ and coupling $t_x(\bm{k})$, where $t_z(R\bm{k}) = -t_z(\bm{k})$. The exchange shifts spin $\sigma$ by $-\sigma J$ on site 1 and $+\sigma J$ on site 2. Diagonalizing the $2\times 2$ Hamiltonian for each spin gives Eq.~(\ref{eq:model}) for the energy difference of the lower bands and the bound $|\Delta E| \le 2\min(|t_z|,|J|)$ for the states nearest in energy. For states paired by sublattice character the separation is $2t_z$ for $t_x \to 0$ and any $J$. The derivation is given in Supplemental Note~5.

\subsection{Deformation series of \ce{RuO2}}

The lattice of \ce{RuO2} was kept at $a = 4.543$~\AA\ and $c = 3.140$~\AA, and the O parameter $u$ was set to 0.30170, 0.30569 (real structure), 0.30970, 0.31218, and 0.31352. This changes the ratio $\alpha = d_{\rm ap}/d_{\rm eq}$ of the apical to the equatorial Ru--O distance from 0.959 to 1.020. For larger $u$ ($\alpha > 1.02$) the calculations converge to the NM state; the points at $\alpha = 1.03$ and 1.04 are such NM calculations. Each Ru has two apical O at $d_{\rm ap} = \sqrt{2}\,ua$ and four equatorial O at $d_{\rm eq} = [2(\tfrac{1}{2}-u)^2a^2 + c^2/4]^{1/2}$. All calculations of this series used $U = 0.125$~Ry and muffin-tin radii of 1.86 (Ru) and 1.60~bohr (O). These radii are smaller than those used for Fig.~\ref{figgen}, because the O atoms approach Ru in part of the series. At the real structure this changes the AM separation of the lower pair from 1.14 to 1.08~eV, while the NM separation stays at 0.97~eV. Total energies, moments, splittings, and band structures are given in Supplemental Note~7.

\subsection{Wannier Hamiltonians}

Maximally localized Wannier functions for the $d$ states of the magnetic atoms and the $p$ states of the ligands were constructed with \wtw{}~\cite{Kunes2010} and \wninety{}~\cite{Pizzi2020} from the AM band structures of \ce{MnTe} ($U = 0.32$~Ry), \ce{CrSb} ($U = 0.148$~Ry), and \ce{RuO2} ($U = 0.087$~Ry). The exchange was then scaled at fixed hopping, and the hopping to individual ligands was scaled at fixed exchange, as described in Supplemental Note~9.

\section{Results}
\label{sec:results}

\subsection{Two meanings of spin splitting and a sublattice criterion}

To track the sublattice origin of each state we use the sublattice polarization
\begin{equation}
P = \frac{w_1 - w_2}{w_1 + w_2},
\label{eq:P}
\end{equation}
where $w_1$ and $w_2$ are the $d$ weights of a state inside the muffin-tin spheres of the two magnetic sites. A spin splitting in the strict sense lifts a degeneracy, so its two partners share the same origin. If the spin-up and spin-down states at the same $\bm{k}$ satisfy $P_\uparrow \approx P_\downarrow$, their energy difference is a true spin splitting. If instead $P_\uparrow \approx -P_\downarrow$, the two states come from different sublattices, and their energy difference is the separation of two bands of different origin that are plotted together. In all compounds studied here the two sublattices are related by a spin-group operation $[C_2\|R]$, which gives $E_{n\downarrow}(\bm{k}) = E_{n\uparrow}(R\bm{k})$ and maps the weights of site 1 onto those of site 2 (Sec.~\ref{sec:methods}). The AM energy difference can therefore be read from one spin channel, and the weights of a spin-down state follow from those of the spin-up state at $R\bm{k}$.

The operation $[C_2\|R]$ is usually pictured as a process. The crystal is rotated by $R$, the spins are flipped by $C_2$, and the original magnetic structure is recovered. Read this way, it suggests that the spin-up and spin-down states at a given $\bm{k}$ are the two spin states of one level. The rotation, however, carries site 1 onto site 2. The spin flip is needed only because the moment that arrives on site 2 points the wrong way. The relation $E_{n\downarrow}(\bm{k}) = E_{n\uparrow}(R\bm{k})$ therefore pairs a state on one sublattice with a state on the other, not the two spin states of one site. The same rotation without the spin flip, $[E\|R]$, is a symmetry of the NM phase, and it already maps the band of site 1 at $\bm{k}$ onto the band of site 2 at $R\bm{k}$. Magnetism does not create this correspondence; it attaches a spin label to each sublattice band. Model studies that treat the sublattice degree of freedom explicitly contain this exchange of sites from the start~\cite{Roig2024}.

\begin{figure*}[tb]
\includegraphics[width=0.9\textwidth]{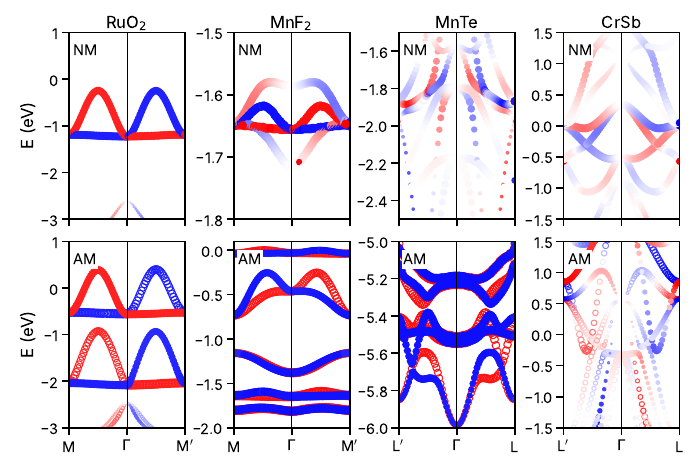}
\caption{\label{figgen}Sublattice-polarized bands with and without magnetism. Bands of \ce{RuO2}, \ce{MnF2}, \ce{MnTe}, and \ce{CrSb} colored by the sublattice polarization $P$ of Eq.~(\ref{eq:P}) (blue: site 1; red: site 2); symbol size is proportional to $w_1 + w_2$. Upper row: NM phase. Lower row: AM phase, spin up (filled) and spin down (open). The weights are transition-metal $d$ weights (for \ce{RuO2}, the $d_{xz}$ and $d_{yz}$ components that form these bands).}
\end{figure*}

A first-principles calculation makes the point concrete, because it performs neither the rotation nor the spin flip. The two magnetic sites enter as inequivalent atoms, so the operations that carry one onto the other are not used, and each spin channel is solved for the crystal as it is. The relation $E_{n\downarrow}(\bm{k}) = E_{n\uparrow}(R\bm{k})$ is not imposed. It emerges from the two self-consistent solutions, and we find it to hold within 3~meV (Supplemental Note~2). Within one spin channel the two sites see their ligands in different orientations along a given $\bm{k}$. In \ce{RuO2}, for example, the apical axis of the Ru2 octahedron lies along M--$\Gamma$ and that of Ru1 lies across it. The Ru2 $d$ state mixes with the $p$ state of its apical O along $\bm{k}$ and disperses, whereas the Ru1 $d$ state has no such partner and stays flat (Fig.~\ref{figgen}). Each state is thus tied to one site by the anisotropy of the crystal before any symmetry is applied. This information is carried by the eigenvectors, not by the energies. The energies show only that the spin-up and spin-down states differ; the eigenvectors show that they come from different sites. Because bands are usually labeled by their spin alone, this information is easily lost. We therefore follow the eigenvectors throughout, through the sublattice polarization $P$.

\subsection{Sublattice-polarized bands without magnetism}

Figure~\ref{figgen} colors the bands of \ce{RuO2}, \ce{MnF2}, \ce{MnTe}, and \ce{CrSb} by $P$. The upper row shows the NM phase. The bands are already sublattice polarized, and the sign of $P$ depends on the direction of $\bm{k}$. In \ce{RuO2} the flat band along M--$\Gamma$ lies on Ru1 ($P = +0.88$), and the dispersive band lies on Ru2 ($P = -0.86$). Along $\Gamma$--M$'$ the two sublattices exchange roles. When each state at $\bm{k}$ is compared with the same band at $R\bm{k}$, the two have opposite signs of $P$ in 94\% of cases for \ce{RuO2}, 93\% for \ce{MnF2}, 96\% for \ce{MnTe}, and 96\% for \ce{CrSb} (states with $|P| > 0.1$; Supplemental Note~3). At a given $\bm{k}$ the Ru1 band and the Ru2 band therefore differ in energy without any magnetism. Halfway along M--$\Gamma$ in \ce{RuO2} the difference is 0.97~eV. It comes from the different orientation of the two sublattice environments with respect to $\bm{k}$.

The lower row shows the AM phase, with spin up (filled circles) and spin down (open circles) in the same panel, as such bands are usually drawn. Each spin channel is the NM band structure with each sublattice band shifted by its own exchange. In spin up the Ru1 flat band moves down by 0.85~eV at every $\bm{k}$ along M--$\Gamma$, and the Ru2 dispersive band moves up by 0.63--0.66~eV. Spin down is the same with Ru1 and Ru2 exchanged. A spin-up band and the spin-down band next to it at the same $\bm{k}$ thus always have opposite colors. For all states with appreciable weight and $|E_\uparrow - E_\downarrow| > 50$~meV we find $P_\uparrow P_\downarrow < 0$, with a mean of $-0.76$ in \ce{RuO2}. Halfway along M--$\Gamma$, $|E_\uparrow - E_\downarrow| = 1.14$~eV, and 0.97~eV of it is already present in the NM phase. In \ce{MnF2} and \ce{MnTe} the Mn $d$ bands lie near the Fermi level in the NM phase and drop by several eV once the moments form, so the two rows cover different energy windows. Their majority $d$ bands in the AM phase are the extreme case: spin up is almost entirely Mn1 and spin down almost entirely Mn2 (mean $P_\uparrow P_\downarrow = -0.83$ in \ce{MnF2} and $-0.87$ in \ce{MnTe}). \ce{CrSb}, an altermagnet with an eV-scale splitting~\cite{Ding2024}, is a metal with strong mixing of Cr $d$ and Sb $p$ states. Within 3~eV of the Fermi level, $P_\uparrow P_\downarrow < 0$ for 71\% of the split states (mean $-0.30$). Closer to the Fermi level many states are shared by the two sublattices, and the sign is no longer systematic. The largest splitting, 1.46~eV near the Fermi level, separates a state shared by both sublattices ($P_\uparrow = +0.12$) from a state that lies mostly on one sublattice ($|P| = 0.79$). It is of the second kind discussed below for band 64 of \ce{KRu4O8}: the splitting follows the difference in sublattice composition between $\bm{k}$ and $R\bm{k}$. Since the magnetic order of \ce{RuO2} is debated~\cite{Hiraishi2024,Kessler2024,Smolyanyuk2024}, we use its AM state as a model of the rutile structure; the analysis does not depend on whether the real material orders.

\subsection{The true spin splitting in \ce{KRu4O8}}

\ce{KRu4O8} was analysed in detail in the work that introduced altermagnets~\cite{Smejkal2022b}. We use it here for a different reason: its moment can be tuned with $U$ while individual bands are followed, a test that was not part of that work. The earlier analysis already contains the ingredients used here. Near the Fermi level the NM bands form pairs that are degenerate at $\Gamma$ and separate away from it; each band of a pair lies mainly on one sublattice, and the sublattice of the lower band switches between $\Gamma$--X and $\Gamma$--Y. In the magnetic phase each sublattice band splits by a nearly $\bm{k}$-independent amount, which Ref.~\cite{Smejkal2022b} called reminiscent of ferromagnets. We go further. This splitting is not merely reminiscent of the exchange splitting of a ferromagnet; it is the same splitting, with the same origin and, as shown below, the same linear dependence on the local moment. The separation between the nearest opposite-spin bands copies the NM separation and was described as a spin splitting by the electric crystal potential, a mechanism also proposed for the 1-eV splitting of \ce{RuO2}. We build on this analysis by asking which of the two quantities is the splitting of one level and which sets the size of the AM splitting.

\begin{figure*}[tb]
\includegraphics[width=0.9\textwidth]{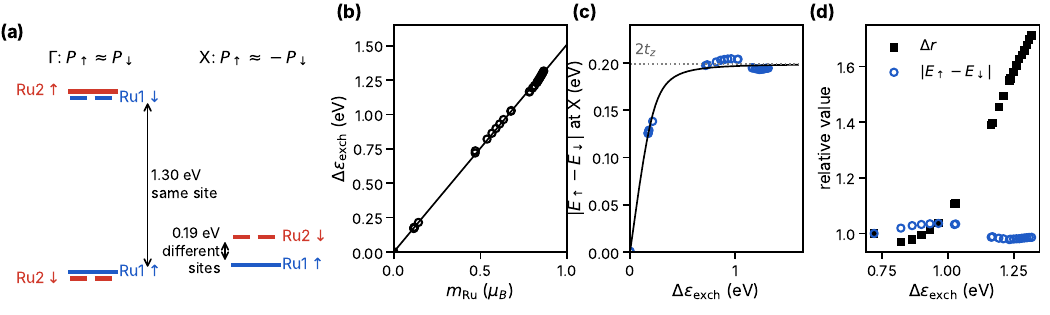}
\caption{\label{figKRu}Bands 62 and 63 of \ce{KRu4O8}. (a) Levels at $\Gamma$ and X for $U = 0.098$~Ry (blue: Ru1; red: Ru2; solid: spin up; dashed: spin down). (b) $\Delta\varepsilon_{\rm exch}$ versus the local Ru moment $m_{\rm Ru}$; the line is $1.51~{\rm eV}/\mu_B \times m_{\rm Ru}$. (c) $|E_\uparrow - E_\downarrow|$ at X; the line is Eq.~(\ref{eq:model}) with $t_z = 0.10$~eV and $t_x = 0.075$~eV. (d) $\Delta r$ and $|E_\uparrow - E_\downarrow|$ at X relative to their values at $m_{\rm Ru} = 0.47~\mu_B$.}
\end{figure*}

We first locate the splitting of one level. At $\Gamma$ the spin-up bands 62 and 63 are Ru1 and Ru2 states, respectively. The spin-group operation that relates the two sublattices maps Ru2 spin up onto Ru1 spin down. The spin-up state of band 63 is therefore the Ru1 spin-down state, and the gap $E_{63}-E_{62}$ at $\Gamma$ separates the spin-up and spin-down states of the same Ru1 orbital. The two partners have $P_\uparrow = +0.97$ and $P_\downarrow = +0.99$ ($U = 0.098$~Ry); they pass the criterion. We call this gap $\Delta\varepsilon_{\rm exch}$. Figure~\ref{figKRu}(b) plots it against the local moment $m_{\rm Ru}$ for $U = 0.070$--0.100~Ry. The moment changes in three steps, from 0 to 0.87~$\mu_B$, and $\Delta\varepsilon_{\rm exch}$ follows it on a single line through the origin, $\Delta\varepsilon_{\rm exch} = 1.51~{\rm eV}/\mu_B \times m_{\rm Ru}$, with an rms deviation of 0.01~eV. This is the Stoner-like exchange splitting of a ferromagnet. It is present in the altermagnet whenever the local moment is nonzero, although the moments of the two sublattices cancel and the net moment is zero.

\subsection{The altermagnetic separation saturates}

Bands 62 and 63 form a fourfold-degenerate level at $\Gamma$ in the NM phase (two sublattices times two spins). Away from $\Gamma$ the level divides into two doubly degenerate branches, each mainly on one sublattice; at X the lower branch has $P = +0.89$ ($U = 0.070$~Ry, $m_{\rm Ru} = 0$). In the magnetic phase the spin-up state at X lies on Ru1 ($P_\uparrow = +0.99$) and the spin-down state on Ru2 ($P_\downarrow = -0.95$), 0.19~eV apart at $U = 0.098$~Ry (Fig.~\ref{figKRu}(a)). This is the energy difference usually reported as the AM spin splitting. By the criterion it is the energy difference between a Ru1 orbital and a Ru2 orbital at the same $\bm{k}$. The orbital weights make the origin explicit. The spin-down state at X reproduces the spin-up state at Y with Ru1 and Ru2, O(4) and O(5), O(6) and O(7), and $p_x$ and $p_y$ exchanged, which is the in-plane quarter turn that relates the two \ce{RuO6} environments. The Ru1 state at X couples mainly to O(5), whereas the Ru2 state at X couples mainly to O(7) (Supplemental Table~3). The two states see differently oriented ligands along the same $\bm{k}$, and this sets their energy difference. At $\Gamma$ the two environments are equivalent and the two states are degenerate. Along $\Gamma$--X the equivalence is lost and the Ru1-up and Ru2-down states separate. No degeneracy of a single band is lifted on the way.

Two observations show that this separation is not produced by the exchange. First, it saturates. Figure~\ref{figKRu}(c) shows $|E_\uparrow - E_\downarrow|$ at X against $\Delta\varepsilon_{\rm exch}$. It is 0.13~eV at $\Delta\varepsilon_{\rm exch} = 0.17$~eV and reaches 0.20~eV at 0.72~eV. Beyond that it stays between 0.19 and 0.20~eV, while $\Delta\varepsilon_{\rm exch}$ grows to 1.32~eV. Over $U = 0.080$--0.100~Ry the width of band 62 changes by only 3\% (0.31--0.32~eV) while the moment grows from 0.54 to 0.87~$\mu_B$, so the hopping is fixed and only the exchange changes. The two-sublattice model of Ref.~\cite{Roig2024},
\begin{equation}
\Delta E = \sqrt{t_x^2 + (t_z + J)^2} - \sqrt{t_x^2 + (t_z - J)^2},
\label{eq:model}
\end{equation}
with $J = \Delta\varepsilon_{\rm exch}/2$, reproduces all points with $t_z = 0.10$~eV and $t_x = 0.075$~eV (rms 4.4~meV). The saturated value is $2t_z = 0.20$~eV, the sublattice anisotropy of the hopping. The exchange only decides which sublattice state takes which spin; once $J$ exceeds $t_z$ it no longer affects the size.

Second, the separation does not follow the sublattice mixing. Each state lies mainly on one sublattice. Let $r$ be the weight on the other, minor sublattice divided by the total Ru $d$ weight of the state, and let $\Delta r = r_\downarrow - r_\uparrow$. Over the same range $\Delta r$ grows by a factor of 1.7, from 0.013 to 0.022, while $|E_\uparrow - E_\downarrow|$ stays within $-2\%$ and $+4\%$ of its value at $m_{\rm Ru} = 0.47~\mu_B$ (Fig.~\ref{figKRu}(d)). The energy difference is fixed by the arrangement of the two sublattice environments, not by how much the states mix.

These results attach numbers to the two quantities of Ref.~\cite{Smejkal2022b}. The nearly $\bm{k}$-independent magnetic splitting is $\Delta\varepsilon_{\rm exch}$; it grows linearly with $m_{\rm Ru}$, as a ferromagnetic exchange splitting does. The separation attributed to the crystal potential is the separation of a Ru1 band and a Ru2 band; it grows with $J$ only while $J < t_z$ and then stays at the sublattice anisotropy $2t_z$. Near $\Gamma$, where $t_z(\bm{k})$ vanishes, the condition $J > t_z(\bm{k})$ always holds, which is why the separation there copies the NM band structure. This is where the usual reading goes wrong. If the 0.2~eV separation were the spin splitting of one band, it would grow with the exchange, as a ferromagnetic exchange splitting does. It does not grow, because it is not the splitting of one band. Seen as a magnetic effect, the saturation is a puzzle; seen as the separation of two sublattice bands, it is what one expects.

\subsection{A splitting from unequal localization: band 64}

\begin{figure}[tb]
\includegraphics[width=\columnwidth,height=0.62\textheight,keepaspectratio]{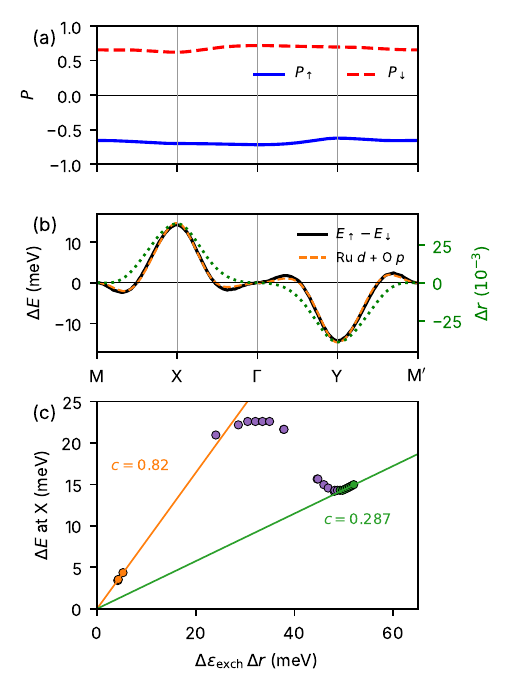}
\caption{\label{figb64}Band 64 of \ce{KRu4O8}. (a) $P_\uparrow$ and $P_\downarrow$ along the path. (b) $E_\uparrow - E_\downarrow$ (solid), the fit including O $p$ (dashed), and $\Delta r$ (dotted), with axes scaled by $c\,\Delta\varepsilon_{\rm exch}$. The lower strip shows the residuals of the fit with the Ru $d$ weight difference alone (rms 2.2~meV) and with the O $p$ weight differences added (rms 0.4~meV). (c) $E_\uparrow - E_\downarrow$ at X versus $\Delta\varepsilon_{\rm exch}\,\Delta r$; colors mark the three regimes, and the lines have slopes $c = 0.82$ and 0.287.}
\end{figure}

The band near 0.9~eV that Ref.~\cite{Smejkal2022b} assigned to the internal magnetic interaction is band 64. It is twofold degenerate in the NM phase, and at X it is shared almost equally by the two sublattices ($P = -0.02$ at $U = 0.070$~Ry). In the magnetic phase the two spin states separate in space rather than in energy. The spin-up state moves onto Ru2 and the spin-down state onto Ru1; at $U = 0.098$~Ry we find $P_\uparrow = -0.71$ and $P_\downarrow = +0.63$ at X. Each state therefore sits on the sublattice where its spin is the minority spin. The product $P_\uparrow P_\downarrow$ is negative at every $\bm{k}$ of the path (Fig.~\ref{figb64}(a)), so band 64 also fails the criterion.

Because both states are minority-spin states, the exchange raises them by almost the same amount. Their energy difference is the remainder of this cancellation, and it is set by how unequally the two states are localized. With $\Delta r$ defined as above, we find
\begin{equation}
E_\uparrow - E_\downarrow = c\,\Delta\varepsilon_{\rm exch}\,\Delta r .
\label{eq:b64}
\end{equation}
Along the path, $\Delta r$ vanishes at $\Gamma$ and M by symmetry and is largest in magnitude at X and Y, and the energy difference follows it (Fig.~\ref{figb64}(b)). The small wiggles of $\pm 2$~meV that $\Delta r$ alone misses come from the O $p$ states. When the corresponding weight differences of the two O pairs are added, the rms residual drops from 2.2 to 0.4~meV and the fit reproduces the full curve (Supplemental Note~4). At X, $\Delta r = 0.039$ and $\Delta\varepsilon_{\rm exch} = 1.30$~eV give $E_\uparrow - E_\downarrow = 14.7$~meV, about 1\% of the exchange splitting. The $\bm{k}$ dependence of this splitting comes from $\Delta r(\bm{k})$, not from the exchange.

Figure~\ref{figb64}(c) tests Eq.~(\ref{eq:b64}) over the $U$ scan. The coefficient $c$ shows three regimes, set by the filling of band 62. While band 62 lies entirely above the Fermi level, $c = 0.81$--0.83 ($U = 0.072$--0.077~Ry). Its bottom reaches the Fermi level at $U = 0.078$~Ry, where the moment jumps, and $c$ falls from 0.87 to 0.57 while the band fills ($U = 0.078$--0.086~Ry). The moment jumps again when the band becomes fully occupied ($U = 0.087$~Ry); $c$ drops to 0.35 and then settles at $0.287 \pm 0.001$ ($U = 0.095$--0.100~Ry). Within each regime the energy difference is proportional to $\Delta\varepsilon_{\rm exch}\,\Delta r$.

Bands 62 and 64 thus share one structure. In both, the spin-up and spin-down states at the same $\bm{k}$ come from different sublattices. They differ in what sets the size. For band 62 the separation already exists in the NM phase, and the exchange only assigns the spin labels; the size is $2t_z$. For band 64 there is no separation in the NM phase. The exchange creates one, but only through the residual asymmetry $\Delta r$, so it stays below 23~meV while $\Delta\varepsilon_{\rm exch}$ reaches 1.3~eV. In neither case is the energy difference between the spin-up and spin-down states at the same $\bm{k}$ the exchange splitting of one level. If it were, it would be of the size of $\Delta\varepsilon_{\rm exch}$, which separates the spin-up and spin-down states of the same orbital on the same site and reaches 1.3~eV. The AM splitting is instead about 0.2~eV for band 62 and below 23~meV for band 64.

\subsection{The strong-exchange limit: \ce{MnTe} and \ce{MnF2}}

\ce{MnTe} and \ce{MnF2} are the opposite limit, in which each spin state lies almost entirely on one sublattice. In \ce{MnTe} ($U = 0.32$~Ry) the majority Mn $d$ bands lie between $-5.7$ and $-3.8$~eV. For bands 19--24 along L$'$--$\Gamma$--L the spin-up states have $P_\uparrow = 0.98$ on average, never below 0.68, and the spin-down states are their mirror image. The same-site exchange splitting, defined as the separation of the Mn1 $d$ weight in the two spin channels at the same $\bm{k}$, is 8.1~eV and varies by less than 0.4~eV along the path (Sec.~\ref{sec:methods}; Supplemental Table~5). Same-spin mixing between the sublattices is therefore negligible. The spin-up band at a given $\bm{k}$ is a Mn1 band, and the spin-down band is a Mn2 band. Their energy difference reaches 0.31~eV. By symmetry it equals $E_{\rm Mn1}(\bm{k}) - E_{\rm Mn1}(R\bm{k})$, the anisotropy of the dispersion of a single sublattice band. It is below 4\% of the exchange splitting.

The response of the two materials to $U$ follows the same rules. In \ce{KRu4O8} the Ru $d$ weight of band 62 hardly depends on $\bm{k}$. A change of $U$ shifts the band almost rigidly, its composition stays fixed, and the splitting stays at $2t_z$. In \ce{MnTe} the Mn $d$ shell is half filled, and between $U = 0.10$ and 0.32~Ry the moment changes by only 5\%. The main effect of $U$ is to move the Mn $d$ states through the Te-derived bands, whose positions change little. The composition of a given band, and its dependence on $\bm{k}$, then change strongly. Band 30, the lowest empty minority-spin band, loses $d$ weight (from 0.67 to 0.45 on average), while the largest difference between its $d$ weight at $\bm{k}$ and at $R\bm{k}$ grows from 0.17 to 0.25. Its splitting follows this difference, $E(\bm{k}) - E(R\bm{k}) = s\,[d(\bm{k}) - d(R\bm{k})]$, along the whole path, with a correlation of 0.99 and $s/\Delta\varepsilon_{\rm exch} = 0.17$--0.20. This is the form of Eq.~(\ref{eq:b64}), and the splitting grows from 0.17 to 0.45~eV. Band 19 behaves in the opposite way. It has little $d$ weight at small $U$ and fills with $d$ weight (from 0.14 to 0.52) as the $d$ states sink into it, but its Te $p$ and Mn $s$ weights stay large; adding the Te $p$ weight difference to the $d$ weight difference accounts for 67--83\% of its splitting (Supplemental Note~6). In every case the splitting follows the $\bm{k}$ dependence of the composition. A band whose composition does not change with $\bm{k}$, like band 62, shows only the saturated value $2t_z$. A band whose composition does change, like band 64 or the \ce{MnTe} bands, shows a splitting that tracks the difference in composition, and the exchange enters only through that difference.

\subsection{Roles of anisotropy and exchange}

\begin{figure*}[tb]
\includegraphics[width=0.9\textwidth]{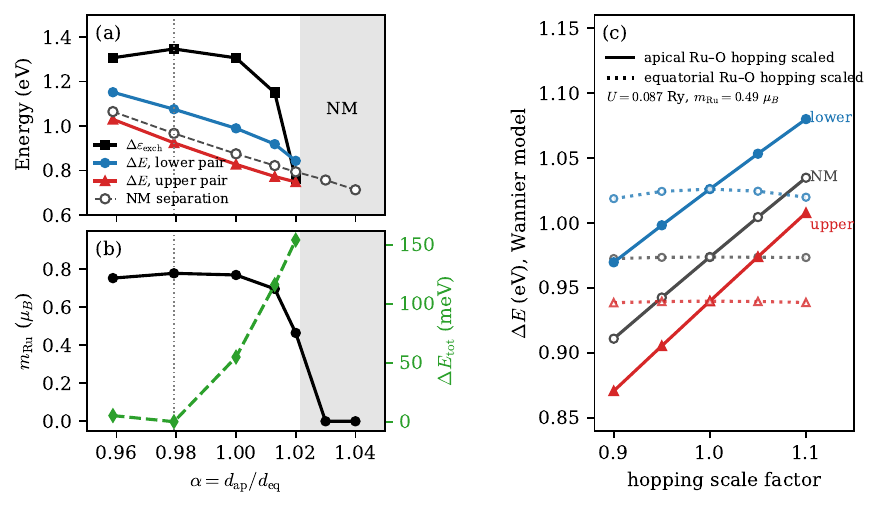}
\caption{\label{figdef}Deformation of the \ce{RuO6} octahedra in \ce{RuO2} and the bond that carries the splitting. (a),(b) DFT, $U = 0.125$~Ry. (a) Exchange splitting $\Delta\varepsilon_{\rm exch}$ at M and AM splitting $\Delta E$ of the lower (majority) and upper (minority) band pairs versus $\alpha = d_{\rm ap}/d_{\rm eq}$; open circles: separation of the Ru1 and Ru2 bands at the same $\bm{k}$ in NM calculations. (b) Ru moment and total-energy difference $\Delta E_{\rm tot}$ per cell relative to the real structure. Dotted line: real structure; shaded: NM. (c) Wannier Hamiltonian ($U = 0.087$~Ry, $m_{\rm Ru} = 0.49~\mu_B$): separation near the middle of M--$\Gamma$ for the NM reference and the two magnetic pairs when only the hopping to the apical O (solid lines) or to the equatorial O (dotted lines) is scaled.}
\end{figure*}

Equation~(\ref{eq:model}) is symmetric in $t_z$ and $J$. Exchanging them leaves $\Delta E$ unchanged, and the bound is $|\Delta E| \le 2\min(|t_z|,|J|)$ (Supplemental Note~5). Read through the energy alone, the exchange and the anisotropic hopping thus appear as equal partners, and Ref.~\cite{Roig2024} describes the splitting as arising through the product $t_z J$. The model of Ref.~\cite{Roig2024} is written in the sublattice basis, so it already contains the information that distinguishes the two. That information is in the eigenvectors, not in the eigenvalues, and a reading based on the energies does not use it. The sublattice polarizations of the two spin states of the same band give
\begin{equation}
P_\uparrow P_\downarrow = \frac{t_z^2 - J^2}{\sqrt{t_x^2 + (t_z + J)^2}\,\sqrt{t_x^2 + (t_z - J)^2}} .
\label{eq:PP}
\end{equation}
Here $P$ is the same quantity as in Eq.~(\ref{eq:P}). In the model, $w_1$ and $w_2$ are the squared components of the eigenvector on the two sites, and for spin $\sigma$ one finds $|P_\sigma| = |t_z - \sigma J|/R_\sigma$, with $R_\sigma = \sqrt{t_x^2 + (t_z - \sigma J)^2}$. The numerator is half the energy difference between the two site orbitals in that spin channel. The anisotropy shifts the two sites by $\pm t_z$, and the exchange shifts them by $\mp\sigma J$. The denominator is half the splitting of the two eigenstates, which also contains the hopping $t_x$ between the sites. $|P|$ is thus the fraction of the eigenstate splitting that comes from the difference between the two sites. When this difference is much larger than $t_x$, each state stays on one site and $|P| \approx 1$; when $t_x$ dominates, the states are shared and $P$ is small. The sign of $P$ tells which site is lower in energy. The product $P_\uparrow P_\downarrow$ compares the two spin channels. The site difference is $t_z - J$ for spin up and $t_z + J$ for spin down. If $|t_z| > |J|$, the anisotropy decides which site is lower, it is the same site in both channels, and the two spin states share it. If $|J| > |t_z|$, the exchange decides, the order of the two sites is reversed between the channels, and the two spin states lie on different sites. The sign of $P_\uparrow P_\downarrow$ therefore records which of the two, the anisotropy or the exchange, sets the order of the two site levels, and the hopping $t_x$ only reduces its magnitude. In the DFT calculations $w_1$ and $w_2$ are the $d$ weights inside the two spheres, so $P$ measures the same thing with the ligand part of the state left out. The product changes sign at $|J| = |t_z|$, for any $t_x$. For $|J| < |t_z|$ the spin-up and spin-down states lie on the same sublattice. Their energy difference is then a splitting of one level, limited by $2|J|$, and the reading as a product applies. For $|J| > |t_z|$ they lie on different sublattices. Their energy difference is then the separation of the two sublattice bands that $t_z$ produces without magnetism, limited by $2|t_z|$, and the exchange attaches the spin labels. Exchanging $t_z$ and $J$ therefore leaves the energy unchanged but changes the character of the splitting (Supplemental Fig.~3). The condition $|J| = |t_z|$ is the one at which Ref.~\cite{Roig2024} finds Weyl lines; here it also marks this change of character. Reference~\cite{Roig2024} also notes that $t_z$ alone splits the NM bands of \ce{RuO2} along A--Z. Following the eigenvectors connects this NM splitting with the AM one: above $|J| = |t_z|$ they are the same separation. All materials studied here lie on that side, with $J/t_z \approx 3.5$--6.5 for band 62 of \ce{KRu4O8}, about 25 for the majority $d$ bands of \ce{MnTe}, and about 1.4 for the bands of \ce{RuO2} in Fig.~\ref{figdef} at the real structure, and all show $P_\uparrow \approx -P_\downarrow$. Only at the end of the \ce{RuO2} deformation series, where the moment collapses, does $J$ fall slightly below $t_z$ (Supplemental Note~7). Where $t_z$ is small compared with $t_x$, as for band 64, the two sublattices are mixed in the NM phase, and only a small part of the bound appears. For real altermagnets the reading of Eq.~(\ref{eq:model}) as a product thus needs a modest revision. The anisotropy sets the size, and the exchange decides how much of it appears. Wannier Hamiltonians of \ce{MnTe}, \ce{CrSb}, and \ce{RuO2}, in which the exchange is scaled at fixed hopping, show the same asymmetry in another form (Supplemental Note~9). The splitting grows with the exchange only while the exchange is small compared with the separation between the $d$ levels and the ligand $p$ levels. Beyond that it passes through a maximum and decreases, because the exchange pushes the $d$ levels away from the ligand states that carry the anisotropy. Stronger hopping along the anisotropic ligand bonds, in contrast, increases the splitting.

\subsection{Changing the ligand geometry at fixed lattice: \ce{RuO2}}

The \ce{KRu4O8} calculations change the exchange at fixed structure. \ce{RuO2} allows the converse test, a change of the structure at nearly fixed exchange (Fig.~\ref{figdef}). We keep the lattice fixed and move the O atoms along $(u,u,0)$. This changes the ratio $\alpha = d_{\rm ap}/d_{\rm eq}$ of the apical to the equatorial Ru--O distance from 0.959 to 1.020, with the same $U = 0.125$~Ry as in Fig.~\ref{figgen} (Supplemental Note~7). A smaller $\alpha$ means a blunter octahedron, a larger $\alpha$ a more elongated one. The real structure, $\alpha = 0.979$, has the lowest total energy (Fig.~\ref{figdef}(b)), so the series samples small deformations around equilibrium. The exchange splitting $\Delta\varepsilon_{\rm exch}$, measured at M between the spin-up and spin-down states of the same Ru orbital, is largest there, 1.35~eV. Toward $\alpha = 1.020$ the moment falls from 0.78 to 0.46~$\mu_B$ and $\Delta\varepsilon_{\rm exch}$ from 1.35 to 0.76~eV. Beyond $\alpha = 1.02$ the solution is NM.

The AM splitting does not follow the exchange (Fig.~\ref{figdef}(a)). We take the separation $\Delta E$ between the flat Ru1 band and the dispersive Ru2 band at its maximum near the middle of M--$\Gamma$, for two pairs near the Fermi level. In the lower pair both states are majority states (Ru1 spin up and Ru2 spin down); in the upper pair both are minority states (Ru1 spin down and Ru2 spin up). $\Delta E$ shows no feature at the real structure, where the exchange is largest, nor where the moment collapses. It decreases almost linearly with $\alpha$, from 1.15 to 0.84~eV for the lower pair and from 1.03 to 0.75~eV for the upper pair. Between $\alpha = 1.013$ and 1.020, $\Delta\varepsilon_{\rm exch}$ drops by 0.39~eV, but $\Delta E$ changes by only 0.08 and 0.02~eV. At $\alpha = 1.020$, $\Delta E$ of the lower pair even exceeds $\Delta\varepsilon_{\rm exch}$. A splitting of one level by the exchange cannot do this. $\Delta E$ is the separation of the two sublattice bands, $2t_z$, set by the shape of the \ce{RuO6} octahedra; the bound $2\min(|t_z|,|J|)$ applies to the states nearest in energy, not to states paired by sublattice character (Supplemental Note~5).

NM calculations at the same $\alpha$ separate the roles of the shape and of the exchange. They give the separation of the Ru1 and Ru2 bands at the same $\bm{k}$ without any exchange (open circles in Fig.~\ref{figdef}(a)). This separation falls with almost the same slope as the two magnetic pairs, $-4.4$~eV per unit of $\alpha$ against $-4.8$ and $-4.6$~eV, and it continues smoothly to $\alpha = 1.03$ and 1.04, where the moment has vanished. The dependence on the octahedral shape thus comes from the NM part. The exchange only adds an offset (Supplemental Table~9). The majority pair lies 0.05--0.12~eV above the NM separation, and this offset follows $\Delta\varepsilon_{\rm exch}$: it is largest near the real structure and smallest at $\alpha = 1.020$. The minority pair lies 0.04--0.05~eV below it, almost independently of $\alpha$. The offset is close to $\tfrac12\Delta\varepsilon_{\rm exch}$ times the difference in $d$ weight between the two states of a pair. This estimate reproduces the majority offsets within 15~meV and gives the sign and about half the size of the minority offsets. The dispersive Ru2 band of the majority pair mixes strongly with its apical O $p$ states ($d$ weight 0.50--0.56, O $p$ weight 0.12--0.15), while the flat Ru1 band has almost no O weight ($d$ weight 0.66--0.69). The exchange lowers the flat band more and widens the separation. In the minority pair the two states have nearly the same $d$ weight (0.61--0.62 and 0.64--0.68), both move up by almost the same amount, and the separation narrows only slightly. The exchange therefore enters only through the difference in composition, as for band 64 of \ce{KRu4O8}. A Wannier Hamiltonian of \ce{RuO2} in which the exchange is varied at fixed hopping reproduces both offsets (Supplemental Note~9). The separation itself exists before the moment appears. The exchange shifts it by a few percent and attaches the spin labels; when the labels are gone, the AM splitting is gone with them. In the usual language this result is hard to state. A splitting regarded as a magnetic effect should shrink with the moment, yet here the moment falls by 40\% and the separation follows only the octahedral shape. In the sublattice picture this is expected: the energy difference belongs to the crystal, and magnetism only decides whether it appears as a spin splitting.

The orbital weights show how the shape enters (Supplemental Table~10). Along M--$\Gamma$ the apical axis of the Ru2 octahedron, along [110], is parallel to $\bm{k}$, while that of Ru1, along $[1\bar{1}0]$, is perpendicular to it. The dispersive Ru2 band carries $p$ weight only from its own apical O, while the flat Ru1 band has almost no O weight. The dispersion of the Ru2 band, and with it $\Delta E$, therefore runs through the apical Ru--O bonds of the sublattice whose apical axis lies along $\bm{k}$. A blunter octahedron has shorter apical bonds and a stronger path along $\bm{k}$, and thus a larger $\Delta E$. As $\alpha$ grows from 0.959 to 1.020, the apical bond lengthens from 1.94 to 2.01~\AA, and the apical O weight of the Ru2 band falls from 0.145 to 0.114. A simple estimate gives the right size. With $d$--$p$ hopping proportional to $d^{-7/2}$, a band width proportional to $d^{-7}$ falls by about 24\% for a 3.9\% longer bond, compared with the 27\% decrease of $\Delta E$. Bond lengths are not the whole story, since $\Delta E$ remains large at $\alpha = 1$, where the apical and equatorial bonds are equal. The 90$^\circ$ rotation of the two octahedra creates the anisotropy; the shape of the octahedra sets its size. The deformation changes bond lengths and the moment together. The Wannier Hamiltonian separates them and identifies the bond that carries the splitting (Fig.~\ref{figdef}(c)). Scaling only the hopping to the apical O by $\pm 10\%$ moves the NM separation by $\pm 6\%$, and both magnetic pairs move with it. Scaling the hopping to the equatorial O leaves all three within 7~meV.

\subsection{The same overlay in a conventional antiferromagnet: Cr}

The same structure is present in a conventional antiferromagnet, where symmetry hides it. We take bcc Cr in a two-site cell. In the NM phase the two sites are related by a translation, and every band has equal Cr1 and Cr2 weights ($|P| < 0.02$ at all $\bm{k}$). There is no sublattice anisotropy, $t_z = 0$, and the bound $2|t_z|$ forbids any AM splitting. In the antiferromagnetic phase the translation still maps Cr1 onto Cr2, and the spin-up and spin-down bands coincide at every $\bm{k}$. To read the site weights of the two members of each pair separately, we use a fixed-spin-moment calculation with a small net moment of 0.1~$\mu_B$. The uniform constraining field shifts all spin-down bands rigidly by 0.32~eV. After this shift is removed, the spin-up and spin-down bands coincide within 3~meV (median), so the band energies are those of the antiferromagnet. The site weights are not (Supplemental Note~8). In the top 1.3~eV of the valence band the spin-up states carry 74\% Cr1 weight, and the spin-down states 73\% Cr2 weight. In the lowest 2~eV of the conduction band the assignment reverses. Each spin-degenerate pair of the antiferromagnet is therefore a Cr1-up band and a Cr2-down band, with $P_\uparrow \approx -P_\downarrow \approx 0.47$. This is the same overlay as in an altermagnet. Each site has its own exchange splitting, but the translation places the Cr1-up band exactly on the Cr2-down band, so the overlay produces no energy difference.

\section{Discussion}
\label{sec:discussion}

The results give one picture for all collinear magnets. On every magnetic site the exchange splits the spin-up and spin-down states of the same orbital. This same-site splitting is the only splitting of one level into two, and it is present in ferromagnets, ferrimagnets, antiferromagnets, and altermagnets alike. What differs is the symmetry that maps the band of one sublattice onto that of the other. In a ferromagnet there is no such map, and the splitting appears directly. In a ferrimagnet the two sites split by different amounts. In a conventional antiferromagnet a translation or inversion places the site-1 spin-up band on the site-2 spin-down band at every $\bm{k}$, and the bands look spin degenerate. In an altermagnet a rotation places the site-1 spin-up band at $\bm{k}$ on the site-2 spin-down band at $R\bm{k}$. At a general $\bm{k}$ these two bands then differ in energy, and this difference is what is called the AM spin splitting. For sublattice-polarized bands its size is the sublattice anisotropy $2|t_z|$, not the exchange. Where the sublattices mix, the exchange enters through the difference in composition between $\bm{k}$ and $R\bm{k}$. This difference also vanishes when the two environments are equivalent, as in Cr. In both cases the anisotropy of the environments is what makes a splitting possible. Throughout, the energies alone cannot tell a splitting of one level from a separation of two sublattice bands, nor the role of the exchange from that of the hopping. The eigenvectors can, and in every case they point to the sublattice environments.

This picture complements the symmetry classification rather than replacing it. Spin-group symmetry remains the condition for altermagnetism: it decides whether the two sublattice bands coincide at every $\bm{k}$, where they may differ, and how the sign of the difference alternates. It does not fix the size of the difference, because the size is a property of the sublattice environments. Two materials with the same spin group can therefore have very different splittings, and the same material can change its splitting under strain without any change of symmetry, as the \ce{RuO2} series shows. The nonrelativistic character of the splitting, often stressed as its defining feature, also needs no separate explanation. Both of its ingredients, the same-site exchange and the sublattice anisotropy, are nonrelativistic, just as the exchange splitting of a ferromagnet is.

The picture agrees with our earlier finding that the AM splitting is controlled by the arrangement of the ligands around the magnetic sites rather than by the exchange~\cite{Jang2026}. The present work identifies why: the splitting is the separation of two sublattice bands, and the ligand arrangement fixes that separation. The two controlled calculations test this from opposite directions. Changing the exchange at fixed structure saturates the splitting; changing the structure at nearly fixed exchange moves it linearly with the octahedral shape.

Several recent calculations fit this picture. In \ce{CaCrO3}, lowering the Hund's coupling from 0.88 to 0.44~eV within DFT$+$DMFT weakens the band renormalization but leaves the AM splitting almost unchanged, although a further reduction destroys the local moments~\cite{Ouyang2026}. In NiAs-type \ce{MnTe} monolayers, the splitting stays between 0.28 and 0.35~eV while $U$ is varied from 1 to 5~eV, and a ferroelastic switch reverses it~\cite{Zhang2026}. In graphene/\ce{MnPS3} heterostructures, the two Mn sublattices occupy inequivalent environments, and pressure enlarges the splitting through stronger interfacial hybridization and charge transfer~\cite{Xiong2026}. In the present picture, both act by making the two sublattice environments more different, and the ferroelastic switch acts by interchanging them. In each case the splitting follows the sublattice environments more closely than the exchange. Correlations decide whether the moments form and renormalize the bands, but the anisotropy that sets the splitting is a one-electron property of the crystal.

The picture has practical consequences for computational materials search. The anisotropy that produces the altermagnetic splitting belongs to the crystal, not to the magnetism. It is already visible in the NM band structure as a sublattice polarization that changes sign with the direction of $\bm{k}$. A NM calculation of $P$ can therefore indicate where, and roughly how strongly, a material will show an altermagnetic splitting once it orders, provided its spin group allows it. In \ce{RuO2}, 0.97 of the 1.14~eV splitting halfway along M--$\Gamma$ is already present without magnetism, and at $\alpha = 1.03$ the full 0.75~eV separation remains after the moment has vanished. Since NM calculations are cheaper and free of the uncertainties of magnetic ground states and $U$, this offers a simple screening step before magnetic calculations. The \ce{RuO2} series also compares the two handles on the splitting directly. A 6\% change of the octahedral shape changes the NM separation by about 25\%, whereas a 43\% drop of the exchange changes the splitting by at most 0.07~eV, about 6\%. For sublattice-polarized bands, large splittings are therefore to be sought by engineering anisotropic sublattice environments, through the shape and orientation of the ligand polyhedra, rather than by enlarging the exchange. Even where the sublattices mix, a larger exchange helps only up to a point. In the Wannier Hamiltonians the splitting passes through a maximum as the exchange grows, and the $d$ bands of \ce{MnTe} and \ce{CrSb} already lie beyond it (Supplemental Note~9). Epitaxial strain, pressure, and substitution of the ligand are natural handles. With a sensitivity of about 45~meV per percent of $\alpha$, a strain of 1--2\% should shift the splitting of \ce{RuO2} by 50--100~meV. Strain and pressure change the lattice as well as the O position, so the response to a given strain needs its own calculation, but the scale is set by the shape of the octahedra. The tuning of the splitting by pressure and by ferroelastic switching reported recently~\cite{Xiong2026,Zhang2026} fits this picture.

The change of view also matters for how altermagnetism is identified in experiments. For a sublattice-polarized pair, the two bands are already separated in the NM phase. A band separation measured without spin resolution, even one that matches an AM calculation, therefore does not by itself show that a material is altermagnetic. It may be the NM separation of two sublattice bands. Evidence requires a spin-resolved measurement, or a separation that disappears at the ordering temperature, which by the analysis above is expected only for bands in which the sublattices mix. Conversely, a large splitting in a magnetic calculation is not evidence that the material orders, because most of it is present without magnetism. \ce{RuO2} illustrates the point: its large calculated splitting made it a prototype altermagnet, yet whether it orders at all is now in doubt~\cite{Hiraishi2024,Kessler2024,Smolyanyuk2024}. As long as the splitting is read as a new magnetic effect, both pitfalls stay hidden. Read as a separation of sublattice bands, they are obvious.

The distinction drawn here also bears on how responses of altermagnets are interpreted. Spin currents and anomalous Hall signals are often discussed in terms of the size of the spin splitting. Because the spin-up and spin-down states at the same $\bm{k}$ live on different sublattices, the relevant matrix elements involve two different sets of orbitals and ligands. A quantitative account of such responses should therefore start from the sublattice-resolved bands rather than from the splitting alone. Testing this, and systematically comparing NM sublattice separations with altermagnetic splittings across many materials, are natural next steps.

The present calculations use GGA$+U$, and the size of the magnetic moments depends on $U$. Our conclusions do not rest on a particular $U$. In \ce{KRu4O8} we vary $U$ deliberately, and the separation saturates over the whole magnetic range. In \ce{MnTe} the splitting follows the composition at every $U$. In \ce{RuO2} the separation is present with and without the moment.

\section{Conclusion}
\label{sec:conclusion}

Spin splitting in collinear magnets has one origin: the exchange on each magnetic site splits the states of that site. An altermagnet differs from a ferromagnet not in this mechanism but in how the split states of its two sublattices are placed relative to each other. Where the NM bands are sublattice polarized, the AM splitting is the energy difference between the spin-up band of one sublattice and the spin-down band of the other. Its size is the NM separation of these two bands, and the ligand environment sets that separation. Calculations for \ce{KRu4O8}, \ce{RuO2}, \ce{MnF2}, \ce{MnTe}, and \ce{CrSb}, in which the exchange and the ligand geometry were varied separately, support this view. The splitting saturates as the exchange grows, follows the shape of the \ce{RuO6} octahedra, and is carried by the apical Ru--O bonds. Where the two sublattices mix, as for the Sb $p$ bands of \ce{CrSb}, the splitting instead grows with the exchange and with the difference in sublattice composition. In both cases the splitting exists only because the two sublattice environments differ, and for sublattice-polarized bands this difference alone sets its size. Symmetry tells where the splitting is allowed. The ligands tell how large it is. The known advantages of altermagnets are not affected by this view, but the way their splitting is understood has to change. As long as the splitting is treated as a new effect of magnetism and symmetry, the search for large splittings will rely on symmetry screening and stronger exchange, and it will miss the quantity that sets the size. Once the splitting is recognized as the ordinary exchange splitting of each sublattice, displaced by the ligands, the route becomes clear. A NM calculation of the sublattice polarization identifies materials with large splittings, and strain, pressure, and chemical substitution that reshape the ligand environment are the tools to make them larger.

\section*{Data availability}

The data that support the findings of this article are not publicly available. The data are available from the author upon reasonable request.


\begin{thebibliography}{30}%
\makeatletter
\providecommand \@ifxundefined [1]{%
 \@ifx{#1\undefined}
}%
\providecommand \@ifnum [1]{%
 \ifnum #1\expandafter \@firstoftwo
 \else \expandafter \@secondoftwo
 \fi
}%
\providecommand \@ifx [1]{%
 \ifx #1\expandafter \@firstoftwo
 \else \expandafter \@secondoftwo
 \fi
}%
\providecommand \natexlab [1]{#1}%
\providecommand \enquote  [1]{``#1''}%
\providecommand \bibnamefont  [1]{#1}%
\providecommand \bibfnamefont [1]{#1}%
\providecommand \citenamefont [1]{#1}%
\providecommand \href@noop [0]{\@secondoftwo}%
\providecommand \href [0]{\begingroup \@sanitize@url \@href}%
\providecommand \@href[1]{\@@startlink{#1}\@@href}%
\providecommand \@@href[1]{\endgroup#1\@@endlink}%
\providecommand \@sanitize@url [0]{\catcode `\\12\catcode `\$12\catcode
  `\&12\catcode `\#12\catcode `\^12\catcode `\_12\catcode `\%12\relax}%
\providecommand \@@startlink[1]{}%
\providecommand \@@endlink[0]{}%
\providecommand \url  [0]{\begingroup\@sanitize@url \@url }%
\providecommand \@url [1]{\endgroup\@href {#1}{\urlprefix }}%
\providecommand \urlprefix  [0]{URL }%
\providecommand \Eprint [0]{\href }%
\providecommand \doibase [0]{https://doi.org/}%
\providecommand \selectlanguage [0]{\@gobble}%
\providecommand \bibinfo  [0]{\@secondoftwo}%
\providecommand \bibfield  [0]{\@secondoftwo}%
\providecommand \translation [1]{[#1]}%
\providecommand \BibitemOpen [0]{}%
\providecommand \bibitemStop [0]{}%
\providecommand \bibitemNoStop [0]{.\EOS\space}%
\providecommand \EOS [0]{\spacefactor3000\relax}%
\providecommand \BibitemShut  [1]{\csname bibitem#1\endcsname}%
\let\auto@bib@innerbib\@empty
\bibitem [{\citenamefont {Šmejkal}\ \emph {et~al.}(2020)\citenamefont
  {Šmejkal}, \citenamefont {Gonz\'alez-Hern\'andez}, \citenamefont
  {Jungwirth},\ and\ \citenamefont {Sinova}}]{Smejkal2020}%
  \BibitemOpen
  \bibfield  {author} {\bibinfo {author} {\bibfnamefont {L.}~\bibnamefont
  {Šmejkal}}, \bibinfo {author} {\bibfnamefont {R.}~\bibnamefont
  {Gonz\'alez-Hern\'andez}}, \bibinfo {author} {\bibfnamefont {T.}~\bibnamefont
  {Jungwirth}},\ and\ \bibinfo {author} {\bibfnamefont {J.}~\bibnamefont
  {Sinova}},\ }\bibfield  {title} {\bibinfo {title} {Crystal time-reversal
  symmetry breaking and spontaneous {H}all effect in collinear
  antiferromagnets},\ }\href@noop {} {\bibfield  {journal} {\bibinfo  {journal}
  {Sci. Adv.}\ }\textbf {\bibinfo {volume} {6}},\ \bibinfo {pages} {eaaz8809}
  (\bibinfo {year} {2020})}\BibitemShut {NoStop}%
\bibitem [{\citenamefont {Hayami}\ \emph {et~al.}(2019)\citenamefont {Hayami},
  \citenamefont {Yanagi},\ and\ \citenamefont {Kusunose}}]{Hayami2019}%
  \BibitemOpen
  \bibfield  {author} {\bibinfo {author} {\bibfnamefont {S.}~\bibnamefont
  {Hayami}}, \bibinfo {author} {\bibfnamefont {Y.}~\bibnamefont {Yanagi}},\
  and\ \bibinfo {author} {\bibfnamefont {H.}~\bibnamefont {Kusunose}},\
  }\bibfield  {title} {\bibinfo {title} {Momentum-dependent spin splitting by
  collinear antiferromagnetic ordering},\ }\href@noop {} {\bibfield  {journal}
  {\bibinfo  {journal} {J. Phys. Soc. Jpn.}\ }\textbf {\bibinfo {volume}
  {88}},\ \bibinfo {pages} {123702} (\bibinfo {year} {2019})}\BibitemShut
  {NoStop}%
\bibitem [{\citenamefont {Yuan}\ \emph {et~al.}(2021)\citenamefont {Yuan},
  \citenamefont {Wang}, \citenamefont {Luo},\ and\ \citenamefont
  {Zunger}}]{Yuan2021}%
  \BibitemOpen
  \bibfield  {author} {\bibinfo {author} {\bibfnamefont {L.-D.}\ \bibnamefont
  {Yuan}}, \bibinfo {author} {\bibfnamefont {Z.}~\bibnamefont {Wang}}, \bibinfo
  {author} {\bibfnamefont {J.-W.}\ \bibnamefont {Luo}},\ and\ \bibinfo {author}
  {\bibfnamefont {A.}~\bibnamefont {Zunger}},\ }\bibfield  {title} {\bibinfo
  {title} {Prediction of low-{Z} collinear and noncollinear antiferromagnetic
  compounds having momentum-dependent spin splitting even without spin-orbit
  coupling},\ }\href@noop {} {\bibfield  {journal} {\bibinfo  {journal} {Phys.
  Rev. Mater.}\ }\textbf {\bibinfo {volume} {5}},\ \bibinfo {pages} {014409}
  (\bibinfo {year} {2021})}\BibitemShut {NoStop}%
\bibitem [{\citenamefont {Mazin}\ \emph {et~al.}(2021)\citenamefont {Mazin},
  \citenamefont {Koepernik}, \citenamefont {Johannes}, \citenamefont
  {Gonz\'alez-Hern\'andez},\ and\ \citenamefont {Šmejkal}}]{Mazin2021}%
  \BibitemOpen
  \bibfield  {author} {\bibinfo {author} {\bibfnamefont {I.~I.}\ \bibnamefont
  {Mazin}}, \bibinfo {author} {\bibfnamefont {K.}~\bibnamefont {Koepernik}},
  \bibinfo {author} {\bibfnamefont {M.~D.}\ \bibnamefont {Johannes}}, \bibinfo
  {author} {\bibfnamefont {R.}~\bibnamefont {Gonz\'alez-Hern\'andez}},\ and\
  \bibinfo {author} {\bibfnamefont {L.}~\bibnamefont {Šmejkal}},\ }\bibfield
  {title} {\bibinfo {title} {Prediction of unconventional magnetism in doped
  \ce{FeSb2}},\ }\href@noop {} {\bibfield  {journal} {\bibinfo  {journal}
  {Proc. Natl. Acad. Sci. U.S.A.}\ }\textbf {\bibinfo {volume} {118}},\
  \bibinfo {pages} {e2108924118} (\bibinfo {year} {2021})}\BibitemShut
  {NoStop}%
\bibitem [{\citenamefont {Šmejkal}\ \emph
  {et~al.}(2022{\natexlab{a}})\citenamefont {Šmejkal}, \citenamefont
  {Sinova},\ and\ \citenamefont {Jungwirth}}]{Smejkal2022a}%
  \BibitemOpen
  \bibfield  {author} {\bibinfo {author} {\bibfnamefont {L.}~\bibnamefont
  {Šmejkal}}, \bibinfo {author} {\bibfnamefont {J.}~\bibnamefont {Sinova}},\
  and\ \bibinfo {author} {\bibfnamefont {T.}~\bibnamefont {Jungwirth}},\
  }\bibfield  {title} {\bibinfo {title} {Emerging research landscape of
  altermagnetism},\ }\href {https://doi.org/10.1103/PhysRevX.12.040501}
  {\bibfield  {journal} {\bibinfo  {journal} {Phys. Rev. X}\ }\textbf {\bibinfo
  {volume} {12}},\ \bibinfo {pages} {040501} (\bibinfo {year}
  {2022}{\natexlab{a}})}\BibitemShut {NoStop}%
\bibitem [{\citenamefont {Šmejkal}\ \emph
  {et~al.}(2022{\natexlab{b}})\citenamefont {Šmejkal}, \citenamefont
  {Sinova},\ and\ \citenamefont {Jungwirth}}]{Smejkal2022b}%
  \BibitemOpen
  \bibfield  {author} {\bibinfo {author} {\bibfnamefont {L.}~\bibnamefont
  {Šmejkal}}, \bibinfo {author} {\bibfnamefont {J.}~\bibnamefont {Sinova}},\
  and\ \bibinfo {author} {\bibfnamefont {T.}~\bibnamefont {Jungwirth}},\
  }\bibfield  {title} {\bibinfo {title} {Beyond conventional ferromagnetism and
  antiferromagnetism: A phase with nonrelativistic spin and crystal rotation
  symmetry},\ }\href {https://doi.org/10.1103/PhysRevX.12.031042} {\bibfield
  {journal} {\bibinfo  {journal} {Phys. Rev. X}\ }\textbf {\bibinfo {volume}
  {12}},\ \bibinfo {pages} {031042} (\bibinfo {year}
  {2022}{\natexlab{b}})}\BibitemShut {NoStop}%
\bibitem [{\citenamefont {Wei}\ \emph {et~al.}(2024)\citenamefont {Wei},
  \citenamefont {Lawrence}, \citenamefont {Tran},\ and\ \citenamefont
  {Ji}}]{Wei2024}%
  \BibitemOpen
  \bibfield  {author} {\bibinfo {author} {\bibfnamefont {C.-C.}\ \bibnamefont
  {Wei}}, \bibinfo {author} {\bibfnamefont {E.}~\bibnamefont {Lawrence}},
  \bibinfo {author} {\bibfnamefont {A.}~\bibnamefont {Tran}},\ and\ \bibinfo
  {author} {\bibfnamefont {H.}~\bibnamefont {Ji}},\ }\bibfield  {title}
  {\bibinfo {title} {Crystal chemistry and design principles of altermagnets},\
  }\href@noop {} {\bibfield  {journal} {\bibinfo  {journal} {ACS Org. Inorg.
  Au}\ }\textbf {\bibinfo {volume} {4}},\ \bibinfo {pages} {604} (\bibinfo
  {year} {2024})}\BibitemShut {NoStop}%
\bibitem [{\citenamefont {Krempask\'y}\ \emph {et~al.}(2024)\citenamefont
  {Krempask\'y}, \citenamefont {{\v{S}}mejkal}, \citenamefont {D{'}Souza},
  \citenamefont {Hajlaoui}, \citenamefont {Springholz}, \citenamefont
  {Uhl{\'i}{\v{r}}ov{\'a}}, \citenamefont {Alarab}, \citenamefont
  {Constantinou}, \citenamefont {Strocov}, \citenamefont {Usanov},
  \citenamefont {Pudelko}, \citenamefont {Gonz{\'a}lez-Hern{\'a}ndez},
  \citenamefont {{Birk Hellenes}}, \citenamefont {Jansa}, \citenamefont
  {Reichlov{\'a}}, \citenamefont {{\v{S}}ob{\'a}{\v{n}}}, \citenamefont
  {Gonzalez~Betancourt}, \citenamefont {Wadley}, \citenamefont {{\v{S}}inova},
  \citenamefont {Kriegner}, \citenamefont {Min{\'a}r}, \citenamefont {Dil},\
  and\ \citenamefont {Jungwirth}}]{Krempasky2023}%
  \BibitemOpen
  \bibfield  {author} {\bibinfo {author} {\bibfnamefont {J.}~\bibnamefont
  {Krempask\'y}}, \bibinfo {author} {\bibfnamefont {L.}~\bibnamefont
  {{\v{S}}mejkal}}, \bibinfo {author} {\bibfnamefont {S.~W.}\ \bibnamefont
  {D{'}Souza}}, \bibinfo {author} {\bibfnamefont {M.}~\bibnamefont {Hajlaoui}},
  \bibinfo {author} {\bibfnamefont {G.}~\bibnamefont {Springholz}}, \bibinfo
  {author} {\bibfnamefont {K.}~\bibnamefont {Uhl{\'i}{\v{r}}ov{\'a}}}, \bibinfo
  {author} {\bibfnamefont {F.}~\bibnamefont {Alarab}}, \bibinfo {author}
  {\bibfnamefont {P.~C.}\ \bibnamefont {Constantinou}}, \bibinfo {author}
  {\bibfnamefont {V.}~\bibnamefont {Strocov}}, \bibinfo {author} {\bibfnamefont
  {D.}~\bibnamefont {Usanov}}, \bibinfo {author} {\bibfnamefont {W.~R.}\
  \bibnamefont {Pudelko}}, \bibinfo {author} {\bibfnamefont {R.}~\bibnamefont
  {Gonz{\'a}lez-Hern{\'a}ndez}}, \bibinfo {author} {\bibfnamefont
  {A.}~\bibnamefont {{Birk Hellenes}}}, \bibinfo {author} {\bibfnamefont
  {Z.}~\bibnamefont {Jansa}}, \bibinfo {author} {\bibfnamefont
  {H.}~\bibnamefont {Reichlov{\'a}}}, \bibinfo {author} {\bibfnamefont
  {Z.}~\bibnamefont {{\v{S}}ob{\'a}{\v{n}}}}, \bibinfo {author} {\bibfnamefont
  {R.~D.}\ \bibnamefont {Gonzalez~Betancourt}}, \bibinfo {author}
  {\bibfnamefont {P.}~\bibnamefont {Wadley}}, \bibinfo {author} {\bibfnamefont
  {J.}~\bibnamefont {{\v{S}}inova}}, \bibinfo {author} {\bibfnamefont
  {D.}~\bibnamefont {Kriegner}}, \bibinfo {author} {\bibfnamefont
  {J.}~\bibnamefont {Min{\'a}r}}, \bibinfo {author} {\bibfnamefont {J.~H.}\
  \bibnamefont {Dil}},\ and\ \bibinfo {author} {\bibfnamefont {T.}~\bibnamefont
  {Jungwirth}},\ }\bibfield  {title} {\bibinfo {title} {Altermagnetic lifting
  of {K}ramers spin degeneracy},\ }\href@noop {} {\bibfield  {journal}
  {\bibinfo  {journal} {Nature}\ }\textbf {\bibinfo {volume} {626}},\ \bibinfo
  {pages} {517} (\bibinfo {year} {2024})}\BibitemShut {NoStop}%
\bibitem [{\citenamefont {Lee}\ \emph {et~al.}(2024)\citenamefont {Lee},
  \citenamefont {Lee}, \citenamefont {Jung}, \citenamefont {Jung},
  \citenamefont {Kim}, \citenamefont {Lee}, \citenamefont {Seok}, \citenamefont
  {Kim}, \citenamefont {Park}, \citenamefont {Šmejkal}, \citenamefont {Kang},\
  and\ \citenamefont {Kim}}]{Lee2024}%
  \BibitemOpen
  \bibfield  {author} {\bibinfo {author} {\bibfnamefont {S.}~\bibnamefont
  {Lee}}, \bibinfo {author} {\bibfnamefont {S.}~\bibnamefont {Lee}}, \bibinfo
  {author} {\bibfnamefont {S.}~\bibnamefont {Jung}}, \bibinfo {author}
  {\bibfnamefont {J.}~\bibnamefont {Jung}}, \bibinfo {author} {\bibfnamefont
  {D.}~\bibnamefont {Kim}}, \bibinfo {author} {\bibfnamefont {Y.}~\bibnamefont
  {Lee}}, \bibinfo {author} {\bibfnamefont {B.}~\bibnamefont {Seok}}, \bibinfo
  {author} {\bibfnamefont {J.}~\bibnamefont {Kim}}, \bibinfo {author}
  {\bibfnamefont {B.~G.}\ \bibnamefont {Park}}, \bibinfo {author}
  {\bibfnamefont {L.}~\bibnamefont {Šmejkal}}, \bibinfo {author}
  {\bibfnamefont {C.-J.}\ \bibnamefont {Kang}},\ and\ \bibinfo {author}
  {\bibfnamefont {C.}~\bibnamefont {Kim}},\ }\bibfield  {title} {\bibinfo
  {title} {Broken {K}ramers degeneracy in altermagnetic {M}n{T}e},\ }\href@noop
  {} {\bibfield  {journal} {\bibinfo  {journal} {Phys. Rev. Lett.}\ }\textbf
  {\bibinfo {volume} {132}},\ \bibinfo {pages} {036702} (\bibinfo {year}
  {2024})}\BibitemShut {NoStop}%
\bibitem [{\citenamefont {Osumi}\ \emph {et~al.}(2024)\citenamefont {Osumi},
  \citenamefont {Souma}, \citenamefont {Aoyama}, \citenamefont {Yamauchi},
  \citenamefont {Honma}, \citenamefont {Nakayama}, \citenamefont {Takahashi},
  \citenamefont {Ohgushi},\ and\ \citenamefont {Sato}}]{Osumi2024}%
  \BibitemOpen
  \bibfield  {author} {\bibinfo {author} {\bibfnamefont {T.}~\bibnamefont
  {Osumi}}, \bibinfo {author} {\bibfnamefont {S.}~\bibnamefont {Souma}},
  \bibinfo {author} {\bibfnamefont {T.}~\bibnamefont {Aoyama}}, \bibinfo
  {author} {\bibfnamefont {K.}~\bibnamefont {Yamauchi}}, \bibinfo {author}
  {\bibfnamefont {A.}~\bibnamefont {Honma}}, \bibinfo {author} {\bibfnamefont
  {K.}~\bibnamefont {Nakayama}}, \bibinfo {author} {\bibfnamefont
  {T.}~\bibnamefont {Takahashi}}, \bibinfo {author} {\bibfnamefont
  {K.}~\bibnamefont {Ohgushi}},\ and\ \bibinfo {author} {\bibfnamefont
  {T.}~\bibnamefont {Sato}},\ }\bibfield  {title} {\bibinfo {title}
  {Observation of a giant band splitting in altermagnetic \ce{MnTe}},\
  }\href@noop {} {\bibfield  {journal} {\bibinfo  {journal} {Phys. Rev. B}\
  }\textbf {\bibinfo {volume} {109}},\ \bibinfo {pages} {115102} (\bibinfo
  {year} {2024})}\BibitemShut {NoStop}%
\bibitem [{\citenamefont {Ding}\ \emph {et~al.}(2024)\citenamefont {Ding},
  \citenamefont {Jiang}, \citenamefont {Chen}, \citenamefont {Tao},
  \citenamefont {Liu}, \citenamefont {Li}, \citenamefont {Liu}, \citenamefont
  {Sun}, \citenamefont {Cheng}, \citenamefont {Liu}, \citenamefont {Yang},
  \citenamefont {Zhang}, \citenamefont {Deng}, \citenamefont {Jing},
  \citenamefont {Huang}, \citenamefont {Shi}, \citenamefont {Ye}, \citenamefont
  {Qiao}, \citenamefont {Wang}, \citenamefont {Guo}, \citenamefont {Feng},\
  and\ \citenamefont {Shen}}]{Ding2024}%
  \BibitemOpen
  \bibfield  {author} {\bibinfo {author} {\bibfnamefont {J.}~\bibnamefont
  {Ding}}, \bibinfo {author} {\bibfnamefont {Z.}~\bibnamefont {Jiang}},
  \bibinfo {author} {\bibfnamefont {X.}~\bibnamefont {Chen}}, \bibinfo {author}
  {\bibfnamefont {Z.}~\bibnamefont {Tao}}, \bibinfo {author} {\bibfnamefont
  {Z.}~\bibnamefont {Liu}}, \bibinfo {author} {\bibfnamefont {T.}~\bibnamefont
  {Li}}, \bibinfo {author} {\bibfnamefont {J.}~\bibnamefont {Liu}}, \bibinfo
  {author} {\bibfnamefont {J.}~\bibnamefont {Sun}}, \bibinfo {author}
  {\bibfnamefont {J.}~\bibnamefont {Cheng}}, \bibinfo {author} {\bibfnamefont
  {J.}~\bibnamefont {Liu}}, \bibinfo {author} {\bibfnamefont {Y.}~\bibnamefont
  {Yang}}, \bibinfo {author} {\bibfnamefont {R.}~\bibnamefont {Zhang}},
  \bibinfo {author} {\bibfnamefont {L.}~\bibnamefont {Deng}}, \bibinfo {author}
  {\bibfnamefont {W.}~\bibnamefont {Jing}}, \bibinfo {author} {\bibfnamefont
  {Y.}~\bibnamefont {Huang}}, \bibinfo {author} {\bibfnamefont
  {Y.}~\bibnamefont {Shi}}, \bibinfo {author} {\bibfnamefont {M.}~\bibnamefont
  {Ye}}, \bibinfo {author} {\bibfnamefont {S.}~\bibnamefont {Qiao}}, \bibinfo
  {author} {\bibfnamefont {Y.}~\bibnamefont {Wang}}, \bibinfo {author}
  {\bibfnamefont {Y.}~\bibnamefont {Guo}}, \bibinfo {author} {\bibfnamefont
  {D.}~\bibnamefont {Feng}},\ and\ \bibinfo {author} {\bibfnamefont
  {D.}~\bibnamefont {Shen}},\ }\bibfield  {title} {\bibinfo {title} {Large band
  splitting in $g$-wave altermagnet \ce{CrSb}},\ }\href@noop {} {\bibfield
  {journal} {\bibinfo  {journal} {Phys. Rev. Lett.}\ }\textbf {\bibinfo
  {volume} {133}},\ \bibinfo {pages} {206401} (\bibinfo {year}
  {2024})}\BibitemShut {NoStop}%
\bibitem [{\citenamefont {Yang}\ \emph {et~al.}(2025)\citenamefont {Yang},
  \citenamefont {Li}, \citenamefont {Yang}, \citenamefont {Li}, \citenamefont
  {Zheng}, \citenamefont {Zhu}, \citenamefont {Pan}, \citenamefont {Xu},
  \citenamefont {Cao}, \citenamefont {Zhao}, \citenamefont {Jana},
  \citenamefont {Zhang}, \citenamefont {Ye}, \citenamefont {Song},
  \citenamefont {Hu}, \citenamefont {Yang}, \citenamefont {Fujii},
  \citenamefont {Vobornik}, \citenamefont {Shi}, \citenamefont {Yuan},
  \citenamefont {Zhang}, \citenamefont {Xu},\ and\ \citenamefont
  {Liu}}]{Yang2025}%
  \BibitemOpen
  \bibfield  {author} {\bibinfo {author} {\bibfnamefont {G.}~\bibnamefont
  {Yang}}, \bibinfo {author} {\bibfnamefont {Z.}~\bibnamefont {Li}}, \bibinfo
  {author} {\bibfnamefont {S.}~\bibnamefont {Yang}}, \bibinfo {author}
  {\bibfnamefont {J.}~\bibnamefont {Li}}, \bibinfo {author} {\bibfnamefont
  {H.}~\bibnamefont {Zheng}}, \bibinfo {author} {\bibfnamefont
  {W.}~\bibnamefont {Zhu}}, \bibinfo {author} {\bibfnamefont {Z.}~\bibnamefont
  {Pan}}, \bibinfo {author} {\bibfnamefont {Y.}~\bibnamefont {Xu}}, \bibinfo
  {author} {\bibfnamefont {S.}~\bibnamefont {Cao}}, \bibinfo {author}
  {\bibfnamefont {W.}~\bibnamefont {Zhao}}, \bibinfo {author} {\bibfnamefont
  {A.}~\bibnamefont {Jana}}, \bibinfo {author} {\bibfnamefont {J.}~\bibnamefont
  {Zhang}}, \bibinfo {author} {\bibfnamefont {M.}~\bibnamefont {Ye}}, \bibinfo
  {author} {\bibfnamefont {Y.}~\bibnamefont {Song}}, \bibinfo {author}
  {\bibfnamefont {L.~H.}\ \bibnamefont {Hu}}, \bibinfo {author} {\bibfnamefont
  {L.}~\bibnamefont {Yang}}, \bibinfo {author} {\bibfnamefont {J.}~\bibnamefont
  {Fujii}}, \bibinfo {author} {\bibfnamefont {I.}~\bibnamefont {Vobornik}},
  \bibinfo {author} {\bibfnamefont {M.}~\bibnamefont {Shi}}, \bibinfo {author}
  {\bibfnamefont {H.}~\bibnamefont {Yuan}}, \bibinfo {author} {\bibfnamefont
  {Y.}~\bibnamefont {Zhang}}, \bibinfo {author} {\bibfnamefont
  {Y.}~\bibnamefont {Xu}},\ and\ \bibinfo {author} {\bibfnamefont
  {Y.}~\bibnamefont {Liu}},\ }\bibfield  {title} {\bibinfo {title}
  {Three-dimensional mapping of the altermagnetic spin splitting in
  \ce{CrSb}},\ }\href@noop {} {\bibfield  {journal} {\bibinfo  {journal}
  {Nature Commun.}\ }\textbf {\bibinfo {volume} {16}},\ \bibinfo {pages} {1442}
  (\bibinfo {year} {2025})}\BibitemShut {NoStop}%
\bibitem [{\citenamefont {Feng}\ \emph {et~al.}(2022)\citenamefont {Feng},
  \citenamefont {Zhou}, \citenamefont {Šmejkal}, \citenamefont {Wu},
  \citenamefont {Zhu}, \citenamefont {Guo}, \citenamefont
  {González-Hernández}, \citenamefont {Wang}, \citenamefont {Yan},
  \citenamefont {Qin}, \citenamefont {Zhang}, \citenamefont {Wu}, \citenamefont
  {Chen}, \citenamefont {Meng}, \citenamefont {Liu}, \citenamefont {Xia},
  \citenamefont {Sinova}, \citenamefont {Jungwirth},\ and\ \citenamefont
  {Liu}}]{Feng2022}%
  \BibitemOpen
  \bibfield  {author} {\bibinfo {author} {\bibfnamefont {Z.}~\bibnamefont
  {Feng}}, \bibinfo {author} {\bibfnamefont {X.}~\bibnamefont {Zhou}}, \bibinfo
  {author} {\bibfnamefont {L.}~\bibnamefont {Šmejkal}}, \bibinfo {author}
  {\bibfnamefont {L.}~\bibnamefont {Wu}}, \bibinfo {author} {\bibfnamefont
  {Z.}~\bibnamefont {Zhu}}, \bibinfo {author} {\bibfnamefont {H.}~\bibnamefont
  {Guo}}, \bibinfo {author} {\bibfnamefont {R.}~\bibnamefont
  {González-Hernández}}, \bibinfo {author} {\bibfnamefont {X.}~\bibnamefont
  {Wang}}, \bibinfo {author} {\bibfnamefont {H.}~\bibnamefont {Yan}}, \bibinfo
  {author} {\bibfnamefont {P.}~\bibnamefont {Qin}}, \bibinfo {author}
  {\bibfnamefont {X.}~\bibnamefont {Zhang}}, \bibinfo {author} {\bibfnamefont
  {H.}~\bibnamefont {Wu}}, \bibinfo {author} {\bibfnamefont {H.}~\bibnamefont
  {Chen}}, \bibinfo {author} {\bibfnamefont {Z.}~\bibnamefont {Meng}}, \bibinfo
  {author} {\bibfnamefont {L.}~\bibnamefont {Liu}}, \bibinfo {author}
  {\bibfnamefont {Z.}~\bibnamefont {Xia}}, \bibinfo {author} {\bibfnamefont
  {J.}~\bibnamefont {Sinova}}, \bibinfo {author} {\bibfnamefont
  {T.}~\bibnamefont {Jungwirth}},\ and\ \bibinfo {author} {\bibfnamefont
  {Z.}~\bibnamefont {Liu}},\ }\bibfield  {title} {\bibinfo {title} {An
  anomalous {H}all effect in altermagnetic ruthenium dioxide},\ }\href@noop {}
  {\bibfield  {journal} {\bibinfo  {journal} {Nat. Electron.}\ }\textbf
  {\bibinfo {volume} {5}},\ \bibinfo {pages} {735} (\bibinfo {year}
  {2022})}\BibitemShut {NoStop}%
\bibitem [{\citenamefont {Hiraishi}\ \emph {et~al.}(2024)\citenamefont
  {Hiraishi}, \citenamefont {Okabe}, \citenamefont {Koda}, \citenamefont
  {Kadono}, \citenamefont {Muroi}, \citenamefont {Hirai},\ and\ \citenamefont
  {Hiroi}}]{Hiraishi2024}%
  \BibitemOpen
  \bibfield  {author} {\bibinfo {author} {\bibfnamefont {M.}~\bibnamefont
  {Hiraishi}}, \bibinfo {author} {\bibfnamefont {H.}~\bibnamefont {Okabe}},
  \bibinfo {author} {\bibfnamefont {A.}~\bibnamefont {Koda}}, \bibinfo {author}
  {\bibfnamefont {R.}~\bibnamefont {Kadono}}, \bibinfo {author} {\bibfnamefont
  {T.}~\bibnamefont {Muroi}}, \bibinfo {author} {\bibfnamefont
  {D.}~\bibnamefont {Hirai}},\ and\ \bibinfo {author} {\bibfnamefont
  {Z.}~\bibnamefont {Hiroi}},\ }\bibfield  {title} {\bibinfo {title}
  {Nonmagnetic ground state in \ce{RuO2} revealed by muon spin rotation},\
  }\href {https://doi.org/10.1103/PhysRevLett.132.166702} {\bibfield  {journal}
  {\bibinfo  {journal} {Phys. Rev. Lett.}\ }\textbf {\bibinfo {volume} {132}},\
  \bibinfo {pages} {166702} (\bibinfo {year} {2024})}\BibitemShut {NoStop}%
\bibitem [{\citenamefont {Keßler}\ \emph {et~al.}(2024)\citenamefont
  {Keßler}, \citenamefont {Garcia-Gassull}, \citenamefont {Suter},
  \citenamefont {Prokscha}, \citenamefont {Salman}, \citenamefont {Khalyavin},
  \citenamefont {Manuel}, \citenamefont {Orlandi}, \citenamefont {Mazin},
  \citenamefont {Valentí},\ and\ \citenamefont {Moser}}]{Kessler2024}%
  \BibitemOpen
  \bibfield  {author} {\bibinfo {author} {\bibfnamefont {P.}~\bibnamefont
  {Keßler}}, \bibinfo {author} {\bibfnamefont {L.}~\bibnamefont
  {Garcia-Gassull}}, \bibinfo {author} {\bibfnamefont {A.}~\bibnamefont
  {Suter}}, \bibinfo {author} {\bibfnamefont {T.}~\bibnamefont {Prokscha}},
  \bibinfo {author} {\bibfnamefont {Z.}~\bibnamefont {Salman}}, \bibinfo
  {author} {\bibfnamefont {D.}~\bibnamefont {Khalyavin}}, \bibinfo {author}
  {\bibfnamefont {P.}~\bibnamefont {Manuel}}, \bibinfo {author} {\bibfnamefont
  {F.}~\bibnamefont {Orlandi}}, \bibinfo {author} {\bibfnamefont {I.~I.}\
  \bibnamefont {Mazin}}, \bibinfo {author} {\bibfnamefont {R.}~\bibnamefont
  {Valentí}},\ and\ \bibinfo {author} {\bibfnamefont {S.}~\bibnamefont
  {Moser}},\ }\bibfield  {title} {\bibinfo {title} {Absence of magnetic order
  in \ce{RuO2}: insights from $\mu$sr spectroscopy and neutron diffraction},\
  }\href {https://doi.org/10.1038/s44306-024-00055-y} {\bibfield  {journal}
  {\bibinfo  {journal} {npj Spintronics}\ }\textbf {\bibinfo {volume} {2}},\
  \bibinfo {pages} {50} (\bibinfo {year} {2024})}\BibitemShut {NoStop}%
\bibitem [{\citenamefont {Smolyanyuk}\ \emph {et~al.}(2024)\citenamefont
  {Smolyanyuk}, \citenamefont {Mazin}, \citenamefont {Garcia-Gassull},\ and\
  \citenamefont {Valent\'{\i}}}]{Smolyanyuk2024}%
  \BibitemOpen
  \bibfield  {author} {\bibinfo {author} {\bibfnamefont {A.}~\bibnamefont
  {Smolyanyuk}}, \bibinfo {author} {\bibfnamefont {I.~I.}\ \bibnamefont
  {Mazin}}, \bibinfo {author} {\bibfnamefont {L.}~\bibnamefont
  {Garcia-Gassull}},\ and\ \bibinfo {author} {\bibfnamefont {R.}~\bibnamefont
  {Valent\'{\i}}},\ }\bibfield  {title} {\bibinfo {title} {Fragility of the
  magnetic order in the prototypical altermagnet \ce{RuO2}},\ }\href
  {https://doi.org/10.1103/PhysRevB.109.134424} {\bibfield  {journal} {\bibinfo
   {journal} {Phys. Rev. B}\ }\textbf {\bibinfo {volume} {109}},\ \bibinfo
  {pages} {134424} (\bibinfo {year} {2024})}\BibitemShut {NoStop}%
\bibitem [{\citenamefont {Zhang}\ \emph {et~al.}(2026)\citenamefont {Zhang},
  \citenamefont {Dong}, \citenamefont {Yan}, \citenamefont {Zhang},
  \citenamefont {Ding}, \citenamefont {Ni},\ and\ \citenamefont
  {Gao}}]{Zhang2026}%
  \BibitemOpen
  \bibfield  {author} {\bibinfo {author} {\bibfnamefont {L.}~\bibnamefont
  {Zhang}}, \bibinfo {author} {\bibfnamefont {J.}~\bibnamefont {Dong}},
  \bibinfo {author} {\bibfnamefont {Y.}~\bibnamefont {Yan}}, \bibinfo {author}
  {\bibfnamefont {L.}~\bibnamefont {Zhang}}, \bibinfo {author} {\bibfnamefont
  {G.}~\bibnamefont {Ding}}, \bibinfo {author} {\bibfnamefont {G.}~\bibnamefont
  {Ni}},\ and\ \bibinfo {author} {\bibfnamefont {G.}~\bibnamefont {Gao}},\
  }\bibfield  {title} {\bibinfo {title} {Screening intrinsic ferroelastic
  altermagnets in nias-type monolayers with anomalous hall conductivity,
  magnetoresistance, and elastoresistance},\ }\bibfield  {journal} {\bibinfo
  {journal} {npj Comput. Mater.}\ }\href
  {https://doi.org/10.1038/s41524-026-02278-5} {10.1038/s41524-026-02278-5}
  (\bibinfo {year} {2026})\BibitemShut {NoStop}%
\bibitem [{\citenamefont {Xiong}\ and\ \citenamefont {Jia}(2026)}]{Xiong2026}%
  \BibitemOpen
  \bibfield  {author} {\bibinfo {author} {\bibfnamefont {W.}~\bibnamefont
  {Xiong}}\ and\ \bibinfo {author} {\bibfnamefont {Y.}~\bibnamefont {Jia}},\
  }\bibfield  {title} {\bibinfo {title} {Switchable altermagnetism and
  luttinger-compensated ferrimagnetism in graphene-\ce{MnPS3}
  heterostructures},\ }\bibfield  {journal} {\bibinfo  {journal} {npj Comput.
  Mater.}\ }\href {https://doi.org/10.1038/s41524-026-02358-6}
  {10.1038/s41524-026-02358-6} (\bibinfo {year} {2026})\BibitemShut {NoStop}%
\bibitem [{\citenamefont {Yuan}\ and\ \citenamefont {Zunger}(2023)}]{Yuan2023}%
  \BibitemOpen
  \bibfield  {author} {\bibinfo {author} {\bibfnamefont {L.-D.}\ \bibnamefont
  {Yuan}}\ and\ \bibinfo {author} {\bibfnamefont {A.}~\bibnamefont {Zunger}},\
  }\bibfield  {title} {\bibinfo {title} {Degeneracy removal of spin bands in
  collinear antiferromagnets with non-interconvertible spin-structure motif
  pair},\ }\href@noop {} {\bibfield  {journal} {\bibinfo  {journal} {Adv.
  Mater.}\ }\textbf {\bibinfo {volume} {35}},\ \bibinfo {pages} {2211966}
  (\bibinfo {year} {2023})}\BibitemShut {NoStop}%
\bibitem [{\citenamefont {Roig}\ \emph {et~al.}(2024)\citenamefont {Roig},
  \citenamefont {Kreisel}, \citenamefont {Yu}, \citenamefont {Andersen},\ and\
  \citenamefont {Agterberg}}]{Roig2024}%
  \BibitemOpen
  \bibfield  {author} {\bibinfo {author} {\bibfnamefont {M.}~\bibnamefont
  {Roig}}, \bibinfo {author} {\bibfnamefont {A.}~\bibnamefont {Kreisel}},
  \bibinfo {author} {\bibfnamefont {Y.}~\bibnamefont {Yu}}, \bibinfo {author}
  {\bibfnamefont {B.~M.}\ \bibnamefont {Andersen}},\ and\ \bibinfo {author}
  {\bibfnamefont {D.~F.}\ \bibnamefont {Agterberg}},\ }\bibfield  {title}
  {\bibinfo {title} {Minimal models for altermagnetism},\ }\href
  {https://doi.org/10.1103/PhysRevB.110.144412} {\bibfield  {journal} {\bibinfo
   {journal} {Phys. Rev. B}\ }\textbf {\bibinfo {volume} {110}},\ \bibinfo
  {pages} {144412} (\bibinfo {year} {2024})}\BibitemShut {NoStop}%
\bibitem [{\citenamefont {Leeb}\ \emph {et~al.}(2024)\citenamefont {Leeb},
  \citenamefont {Mook}, \citenamefont {Šmejkal},\ and\ \citenamefont
  {Knolle}}]{Leeb2024}%
  \BibitemOpen
  \bibfield  {author} {\bibinfo {author} {\bibfnamefont {V.}~\bibnamefont
  {Leeb}}, \bibinfo {author} {\bibfnamefont {A.}~\bibnamefont {Mook}}, \bibinfo
  {author} {\bibfnamefont {L.}~\bibnamefont {Šmejkal}},\ and\ \bibinfo
  {author} {\bibfnamefont {J.}~\bibnamefont {Knolle}},\ }\bibfield  {title}
  {\bibinfo {title} {Spontaneous formation of altermagnetism from orbital
  ordering},\ }\href@noop {} {\bibfield  {journal} {\bibinfo  {journal} {Phys.
  Rev. Lett.}\ }\textbf {\bibinfo {volume} {132}},\ \bibinfo {pages} {236701}
  (\bibinfo {year} {2024})}\BibitemShut {NoStop}%
\bibitem [{\citenamefont {Lee}\ \emph {et~al.}(2025)\citenamefont {Lee},
  \citenamefont {Kim},\ and\ \citenamefont {Kim}}]{Lee2025}%
  \BibitemOpen
  \bibfield  {author} {\bibinfo {author} {\bibfnamefont {S.}~\bibnamefont
  {Lee}}, \bibinfo {author} {\bibfnamefont {M.}~\bibnamefont {Kim}},\ and\
  \bibinfo {author} {\bibfnamefont {C.}~\bibnamefont {Kim}},\ }\bibfield
  {title} {\bibinfo {title} {Microscopic origin of the spin-splitting in
  altermagnets},\ }\href {https://doi.org/10.1016/j.cap.2025.07.004} {\bibfield
   {journal} {\bibinfo  {journal} {Curr. Appl. Phys.}\ }\textbf {\bibinfo
  {volume} {79}},\ \bibinfo {pages} {29} (\bibinfo {year} {2025})}\BibitemShut
  {NoStop}%
\bibitem [{\citenamefont {Blaha}\ \emph {et~al.}(2019)\citenamefont {Blaha},
  \citenamefont {Schwarz}, \citenamefont {Madsen}, \citenamefont {Kvasnicka},
  \citenamefont {Luitz}, \citenamefont {Laskowsk}, \citenamefont {Tran},
  \citenamefont {Marks},\ and\ \citenamefont {Marks}}]{Blaha2019}%
  \BibitemOpen
  \bibfield  {author} {\bibinfo {author} {\bibfnamefont {P.}~\bibnamefont
  {Blaha}}, \bibinfo {author} {\bibfnamefont {K.}~\bibnamefont {Schwarz}},
  \bibinfo {author} {\bibfnamefont {G.}~\bibnamefont {Madsen}}, \bibinfo
  {author} {\bibfnamefont {D.}~\bibnamefont {Kvasnicka}}, \bibinfo {author}
  {\bibfnamefont {J.}~\bibnamefont {Luitz}}, \bibinfo {author} {\bibfnamefont
  {R.}~\bibnamefont {Laskowsk}}, \bibinfo {author} {\bibfnamefont
  {F.}~\bibnamefont {Tran}}, \bibinfo {author} {\bibfnamefont {L.}~\bibnamefont
  {Marks}},\ and\ \bibinfo {author} {\bibfnamefont {L.}~\bibnamefont {Marks}},\
  }\href@noop {} {\emph {\bibinfo {title} {{WIEN}2k: {A}n {A}ugmented {P}lane
  {W}ave Plus {L}ocal {O}rbitals {P}rogram for {C}alculating {C}rystal
  {P}roperties}}}\ (\bibinfo  {publisher} {Techn. Universitat},\ \bibinfo
  {address} {Wien},\ \bibinfo {year} {2019})\BibitemShut {NoStop}%
\bibitem [{\citenamefont {Perdew}\ \emph {et~al.}(1996)\citenamefont {Perdew},
  \citenamefont {Burke},\ and\ \citenamefont {Ernzerhof}}]{Perdew1996}%
  \BibitemOpen
  \bibfield  {author} {\bibinfo {author} {\bibfnamefont {J.~P.}\ \bibnamefont
  {Perdew}}, \bibinfo {author} {\bibfnamefont {K.}~\bibnamefont {Burke}},\ and\
  \bibinfo {author} {\bibfnamefont {M.}~\bibnamefont {Ernzerhof}},\ }\bibfield
  {title} {\bibinfo {title} {Generalized gradient approximation made simple},\
  }\href@noop {} {\bibfield  {journal} {\bibinfo  {journal} {Phys. Rev. Lett.}\
  }\textbf {\bibinfo {volume} {77}},\ \bibinfo {pages} {3865} (\bibinfo {year}
  {1996})}\BibitemShut {NoStop}%
\bibitem [{\citenamefont {Anisimov}\ \emph {et~al.}(1993)\citenamefont
  {Anisimov}, \citenamefont {Solovyev}, \citenamefont {Korotin}, \citenamefont
  {Czyżyk},\ and\ \citenamefont {Sawatzky}}]{Anisimov1993}%
  \BibitemOpen
  \bibfield  {author} {\bibinfo {author} {\bibfnamefont {V.~I.}\ \bibnamefont
  {Anisimov}}, \bibinfo {author} {\bibfnamefont {I.~V.}\ \bibnamefont
  {Solovyev}}, \bibinfo {author} {\bibfnamefont {M.~A.}\ \bibnamefont
  {Korotin}}, \bibinfo {author} {\bibfnamefont {M.~T.}\ \bibnamefont
  {Czyżyk}},\ and\ \bibinfo {author} {\bibfnamefont {G.~A.}\ \bibnamefont
  {Sawatzky}},\ }\bibfield  {title} {\bibinfo {title} {Density-functional
  theory and {N}i{O} photoemission spectra},\ }\href@noop {} {\bibfield
  {journal} {\bibinfo  {journal} {Phys. Rev. B}\ }\textbf {\bibinfo {volume}
  {48}},\ \bibinfo {pages} {16929} (\bibinfo {year} {1993})}\BibitemShut
  {NoStop}%
\bibitem [{SM()}]{SM}%
  \BibitemOpen
  \href@noop {} {}\bibinfo {note} {See Supplemental Material at [URL will be
  inserted by publisher] for computational details, additional band structures,
  the two-sublattice model, and the Wannier analysis (Supplemental Notes 1--9,
  Supplemental Figures 1--8, and Supplemental Tables 1--12)}\BibitemShut
  {NoStop}%
\bibitem [{\citenamefont {Kuneš}\ \emph {et~al.}(2010)\citenamefont {Kuneš},
  \citenamefont {Arita}, \citenamefont {Wissgott}, \citenamefont {Toschi},
  \citenamefont {Ikeda},\ and\ \citenamefont {Held}}]{Kunes2010}%
  \BibitemOpen
  \bibfield  {author} {\bibinfo {author} {\bibfnamefont {J.}~\bibnamefont
  {Kuneš}}, \bibinfo {author} {\bibfnamefont {R.}~\bibnamefont {Arita}},
  \bibinfo {author} {\bibfnamefont {P.}~\bibnamefont {Wissgott}}, \bibinfo
  {author} {\bibfnamefont {A.}~\bibnamefont {Toschi}}, \bibinfo {author}
  {\bibfnamefont {H.}~\bibnamefont {Ikeda}},\ and\ \bibinfo {author}
  {\bibfnamefont {K.}~\bibnamefont {Held}},\ }\bibfield  {title} {\bibinfo
  {title} {Wien2wannier: From linearized augmented plane waves to maximally
  localized {W}annier functions},\ }\href
  {https://doi.org/10.1016/j.cpc.2010.08.005} {\bibfield  {journal} {\bibinfo
  {journal} {Comput. Phys. Commun.}\ }\textbf {\bibinfo {volume} {181}},\
  \bibinfo {pages} {1888} (\bibinfo {year} {2010})}\BibitemShut {NoStop}%
\bibitem [{\citenamefont {Pizzi}\ \emph {et~al.}(2020)\citenamefont {Pizzi},
  \citenamefont {Vitale}, \citenamefont {Arita}, \citenamefont {Blügel},
  \citenamefont {Freimuth}, \citenamefont {Géranton}, \citenamefont
  {Gibertini}, \citenamefont {Gresch}, \citenamefont {Johnson}, \citenamefont
  {Koretsune}, \citenamefont {Ibañez-Azpiroz}, \citenamefont {Lee},
  \citenamefont {Lihm}, \citenamefont {Marchand}, \citenamefont {Marrazzo},
  \citenamefont {Mokrousov}, \citenamefont {Mustafa}, \citenamefont {Nohara},
  \citenamefont {Nomura}, \citenamefont {Paulatto}, \citenamefont {Poncé},
  \citenamefont {Ponweiser}, \citenamefont {Qiao}, \citenamefont {Thöle},
  \citenamefont {Tsirkin}, \citenamefont {Wierzbowska}, \citenamefont
  {Marzari}, \citenamefont {Vanderbilt}, \citenamefont {Souza}, \citenamefont
  {Mostofi},\ and\ \citenamefont {Yates}}]{Pizzi2020}%
  \BibitemOpen
  \bibfield  {author} {\bibinfo {author} {\bibfnamefont {G.}~\bibnamefont
  {Pizzi}}, \bibinfo {author} {\bibfnamefont {V.}~\bibnamefont {Vitale}},
  \bibinfo {author} {\bibfnamefont {R.}~\bibnamefont {Arita}}, \bibinfo
  {author} {\bibfnamefont {S.}~\bibnamefont {Blügel}}, \bibinfo {author}
  {\bibfnamefont {F.}~\bibnamefont {Freimuth}}, \bibinfo {author}
  {\bibfnamefont {G.}~\bibnamefont {Géranton}}, \bibinfo {author}
  {\bibfnamefont {M.}~\bibnamefont {Gibertini}}, \bibinfo {author}
  {\bibfnamefont {D.}~\bibnamefont {Gresch}}, \bibinfo {author} {\bibfnamefont
  {C.}~\bibnamefont {Johnson}}, \bibinfo {author} {\bibfnamefont
  {T.}~\bibnamefont {Koretsune}}, \bibinfo {author} {\bibfnamefont
  {J.}~\bibnamefont {Ibañez-Azpiroz}}, \bibinfo {author} {\bibfnamefont
  {H.}~\bibnamefont {Lee}}, \bibinfo {author} {\bibfnamefont {J.-M.}\
  \bibnamefont {Lihm}}, \bibinfo {author} {\bibfnamefont {D.}~\bibnamefont
  {Marchand}}, \bibinfo {author} {\bibfnamefont {A.}~\bibnamefont {Marrazzo}},
  \bibinfo {author} {\bibfnamefont {Y.}~\bibnamefont {Mokrousov}}, \bibinfo
  {author} {\bibfnamefont {J.~I.}\ \bibnamefont {Mustafa}}, \bibinfo {author}
  {\bibfnamefont {Y.}~\bibnamefont {Nohara}}, \bibinfo {author} {\bibfnamefont
  {Y.}~\bibnamefont {Nomura}}, \bibinfo {author} {\bibfnamefont
  {L.}~\bibnamefont {Paulatto}}, \bibinfo {author} {\bibfnamefont
  {S.}~\bibnamefont {Poncé}}, \bibinfo {author} {\bibfnamefont
  {T.}~\bibnamefont {Ponweiser}}, \bibinfo {author} {\bibfnamefont
  {J.}~\bibnamefont {Qiao}}, \bibinfo {author} {\bibfnamefont {F.}~\bibnamefont
  {Thöle}}, \bibinfo {author} {\bibfnamefont {S.~S.}\ \bibnamefont {Tsirkin}},
  \bibinfo {author} {\bibfnamefont {M.}~\bibnamefont {Wierzbowska}}, \bibinfo
  {author} {\bibfnamefont {N.}~\bibnamefont {Marzari}}, \bibinfo {author}
  {\bibfnamefont {D.}~\bibnamefont {Vanderbilt}}, \bibinfo {author}
  {\bibfnamefont {I.}~\bibnamefont {Souza}}, \bibinfo {author} {\bibfnamefont
  {A.~A.}\ \bibnamefont {Mostofi}},\ and\ \bibinfo {author} {\bibfnamefont
  {J.~R.}\ \bibnamefont {Yates}},\ }\bibfield  {title} {\bibinfo {title}
  {Wannier90 as a community code: new features and applications},\ }\href@noop
  {} {\bibfield  {journal} {\bibinfo  {journal} {J. Phys. Cond. Matt.}\
  }\textbf {\bibinfo {volume} {32}},\ \bibinfo {pages} {165902} (\bibinfo
  {year} {2020})}\BibitemShut {NoStop}%
\bibitem [{\citenamefont {Jang}\ and\ \citenamefont {Rhee}(2026)}]{Jang2026}%
  \BibitemOpen
  \bibfield  {author} {\bibinfo {author} {\bibfnamefont {J.}~\bibnamefont
  {Jang}}\ and\ \bibinfo {author} {\bibfnamefont {J.~Y.}\ \bibnamefont
  {Rhee}},\ }\href {https://arxiv.org/abs/2609.12931} {\bibinfo {title} {Spin
  splitting without symmetry: a nearly compensated ferrimagnet and the origin
  of altermagnetism}} (\bibinfo {year} {2026}),\ \Eprint
  {https://arxiv.org/abs/2609.12931} {arXiv:2609.12931 [cond-mat.str-el]}
  \BibitemShut {NoStop}%
\bibitem [{\citenamefont {Ouyang}\ \emph {et~al.}(2026)\citenamefont {Ouyang},
  \citenamefont {Guo}, \citenamefont {He},\ and\ \citenamefont
  {Lu}}]{Ouyang2026}%
  \BibitemOpen
  \bibfield  {author} {\bibinfo {author} {\bibfnamefont {Z.}~\bibnamefont
  {Ouyang}}, \bibinfo {author} {\bibfnamefont {P.-J.}\ \bibnamefont {Guo}},
  \bibinfo {author} {\bibfnamefont {R.-Q.}\ \bibnamefont {He}},\ and\ \bibinfo
  {author} {\bibfnamefont {Z.-Y.}\ \bibnamefont {Lu}},\ }\bibfield  {title}
  {\bibinfo {title} {Hund’s physics-driven strong correlation in the
  altermagnet \ce{CaCrO3}},\ }\bibfield  {journal} {\bibinfo  {journal} {npj
  Comput. Mater.}\ }\href {https://doi.org/10.1038/s41524-026-02392-4}
  {10.1038/s41524-026-02392-4} (\bibinfo {year} {2026})\BibitemShut {NoStop}%
\end{thebibliography}
%

\end{document}